%% file: main.tex
\documentclass[reprint,aps,pre,groupedaddress]{revtex4-2}

\usepackage{pakets}

\usepackage{definitions}

\input{acronyms.tex}

\begin{document}

\title{Computational Assessment of the Polynomially Filtered Riemannian CG Method for Many-Body Localization}

\author{Konrad H. Böttger}
\email[]{Contact author: boettger@ins.uni-bonn.de}
\affiliation{Institute for Numerical Simulation, University of Bonn, 53115 Bonn, Germany}

\author{Jürgen Dölz}
\email[]{Contact author: doelz@ins.uni-bonn.de}
\affiliation{Institute for Numerical Simulation, University of Bonn, 53115 Bonn, Germany}

\author{David J. Luitz}
\email[]{Contact author: david.luitz@uni-bonn.de}
\affiliation{Institute of Physics, University of Bonn, 53115 Bonn, Germany}

\date{04.12.2026}

\input{sections/abstract.tex}

\maketitle

\input{sections/introduction.tex}

\input{sections/riemannian_cg_method.tex}

\input{sections/polynomial_filter.tex}

\input{sections/numerical_results.tex}

\input{sections/conclusion.tex}

\input{sections/acknowledgments.tex}

\input{sections/data_availability.tex}

\input{sections/ai_statement.tex}

\bibliography{bibliography.bib}

\end{document}

%% file: acronyms.tex
\newacronym{dmrg}{DMRG}{Density Matrix Renormalization Group}
\newacronym{rcg}{RCG}{\Riemannian~Conjugate Gradient}
\newacronym{svd}{SVD}{Singular Value Decomposition}
\newacronym{cg}{CG}{Conjugate Gradient}
\newacronym{mbl}{MBL}{Many-Body Localization}
\newacronym{dos}{DOS}{Density of States}
\newacronym{prcg}{PRCG}{Polynomially Filtered RCG}
\newacronym{mps}{MPS}{Matrix Product State}
\newacronym{tt}{TT}{Tensor Train}
\newacronym{eth}{ETH}{Eigenstate Thermalization Hypothesis}
\newacronym{fdmrg}{DMRG[f]}{Folded DMRG}
\newacronym{simps}{SIMPS}{Shift-and-Invert MPS}
\newacronym{polfed}{POLFED}{Polynomially Filtered ED}
\newacronym{ed}{ED}{Exact Diagonalization}
\newacronym{full_prcg}{PRCG}{Polynomially Filtered \Riemannian~Conjugate Gradient}
\newacronym{full_polfed}{POLFED}{Polynomially Filtered Exact Diagonalization}

%% file: sections/abstract.tex
\begin{abstract}
    Computing interior eigenvalues of \gls{mbl} systems is crucial for understanding their spectral and dynamical properties, but challenging due to the high eigenvalue density in the middle of the spectrum and the exponential growth of the \Hilbert~space with system size. However, since \gls{mbl} eigenstates exhibit low entanglement even in the middle of the spectrum, they are well approximated by low-rank matrices or \glspl{mps}. Full-vector methods such as \gls{full_polfed} operate on the entire \Hilbert~space and recover the low-rank structure a posteriori by truncation, causing higher computational costs than necessary.~\gls{mps}-based methods are usually more efficient, but require truncation to preserve the low rank of the eigenstates, which can degrade the eigenvalue accuracy needed to resolve the dense interior spectrum. We address both issues with a \gls{full_prcg} method, building on~\cite{Krumnow_2021}, that optimizes directly on the fixed-rank manifold, yielding more accurate eigenvalues at a given rank. In numerical experiments on a one-dimensional disordered spin chain with an \gls{mbl} \Hamiltonian, we study the convergence of the \gls{full_prcg} method as a function of rank and compare it with the truncated eigenspace method, which applies the truncation after the fact. With an informed initialization, the \gls{full_prcg} method is up to an order of magnitude more accurate at the same rank, particularly for small disorder strengths or large numbers of eigenvalues.
\end{abstract}

\glsresetall

%% file: sections/introduction.tex
\section{Introduction}

\subsection{Motivation}

Isolated quantum systems with interactions and strong disorder can exhibit a dynamical phase called \gls{mbl}~\cite{Nandkishore_2015, Basko_2006, Gornyi_2005, Abanin_2019, Alet_2018}. The eigenstates of interacting systems generically satisfy the \gls{eth}, which implies that local observables relax to their thermal equilibrium values~\cite{Srednicki_1994, Rigol_2008, Dalessio_2016, Deutsch_1991}. In \gls{mbl} systems, however, strong disorder causes the eigenstates to violate the \gls{eth}, so that these systems fail to thermalize~\cite{Nandkishore_2015, Pal_2010, Luitz_2016}.

The \gls{mbl} phase can be viewed as an extension of Anderson localization to interacting systems~\cite{Anderson_1958, Suntajs_2020}. It is characterized by an extensive set of quasi-local integrals of motion, the so-called l-bits~\cite{Serbyn_2013, Huse_2014, Ros_2015, Imbrie_2016}. As a consequence, \gls{mbl} systems retain memory of their initial conditions~\cite{Nandkishore_2015}. Signatures of \gls{mbl} have been observed in experiments with ultracold atoms~\cite{Choi_2016, Lukin_2019, Schreiber_2015}, yet central questions remain open, most notably whether the \gls{mbl} phase is stable in the thermodynamic limit~\cite{Suntajs_2020, Sierant_2025, Deroeck_2024}. Addressing such questions requires numerical studies of systems large enough to control finite-size effects.

While conventional quantum phases are characterized by their ground states, \gls{mbl} is a property of highly excited eigenstates~\cite{Pal_2010,Nandkishore_2015, Huse_2013}. Studying the \gls{mbl} phase therefore requires eigenpairs of the system's \Hamiltonian~$\Operator{H}$ near a target energy~$\sigma$ in the middle of the spectrum. The eigenvalues determine the level statistics, which distinguish the \gls{mbl} phase (\Poisson) from the thermal phase (\Wigner--\Dyson)~\cite{Song_2000, Oganesyan_2007, Luitz_2015}, while the eigenvectors give access to diagnostics such as the entanglement entropy~\cite{Bauer_2013, Kjall_2014} and the expectation values of local observables~\cite{Luitz_2016, Colmenarez_2019}. Computing these eigenpairs is challenging because the dimension $\MLBDim = 2^L$ of the underlying \Hilbert~space grows exponentially with the number of spins~$L$, and the level spacing in the middle of the spectrum decreases exponentially with~$L$.

However, unlike thermal eigenstates, which obey a volume law, \gls{mbl} eigenstates obey an area law for the entanglement entropy even in the middle of the spectrum~\cite{Bauer_2013, Serbyn_2013, Kjall_2014}. If an eigenvector is reshaped into a matrix according to a bipartition of the chain, the singular values of this matrix are the \Schmidt~coefficients, which determine the entanglement entropy~\cite{Nielsen_2010}. For \gls{mbl} eigenstates, these coefficients decay rapidly~\cite{Serbyn_2016}, so the eigenvector is well approximated by a low-rank matrix or \gls{mps}~\cite{Khemani_2016, Yu_2017, Eckhart_1936}. Restricting the search space to a low-rank manifold from the outset therefore turns the interior eigenvalue problem into a low-rank eigenvalue problem and can reduce memory and computational cost.

For this restriction to pay off, the low-rank structure has to be preserved throughout the computation rather than imposed on its result. Forming full-size vectors along the way would negate any savings. Moreover, departures from the manifold are typically corrected by a truncated \gls{svd}, which is optimal in the \Frobenius~norm~\cite{Eckhart_1936} but not necessarily with regard to the approximation of the eigenvalues. Since the level spacing near~$\sigma$ decreases exponentially with~$L$, even small eigenvalue errors can distort diagnostics such as the level statistics. The eigenpairs should therefore be optimized directly on the low-rank manifold.

\subsection{Related Work}

Significant progress has been made in developing numerical methods for computing eigenpairs of many-body quantum systems~\cite{Sierant_2025}. However, many of these methods are limited either to small systems or to extremal eigenpairs.~\gls{ed} gives access to the full spectrum, but its cost scales exponentially with the system size, which restricts it to small systems~\cite{Sierant_2025, Weise_2008}. \Krylov~methods such as the \Lanczos~algorithm reach larger systems, but they converge to extremal eigenvalues and do not take advantage of the low-rank structure of \gls{mbl} eigenstates~\cite{Saad_2011}.

The \gls{dmrg} exploits low entanglement by using \glspl{mps}, but it likewise targets the ground state~\cite{White_1992,Schollwoeck_2011}. Excited-state variants, such as DMRG-X~\cite{Khemani_2016} and \gls{fdmrg}~\cite{Baiardi_2019}, extend it to highly excited eigenstates, but each has drawbacks. DMRG-X replaces the energy minimization in each local update by selecting the eigenvector with maximal overlap with the current state. Starting from a product state, it converges to an eigenstate whose energy is determined by the initial state rather than prescribed. It therefore cannot systematically target the eigenpairs closest to~$\sigma$, as required, for instance, for level statistics.~\gls{fdmrg} instead minimizes the mean squared deviation of the energy from~$\sigma$, that is, it applies \gls{dmrg} to the folded operator ${(\Operator{H} - \sigma)}^2$, whose smallest eigenvalues correspond to the eigenvalues of $\Operator{H}$ closest to~$\sigma$. However, folding squares the already exponentially small relative gaps near~$\sigma$, which considerably slows down convergence. Moreover, for both methods, two-site updates increase the bond dimension, so the iterates leave the low-rank manifold and must be truncated back onto it, which need not be optimal for the eigenvalues.

Shift-and-invert maps the eigenvalues closest to~$\sigma$ to the extremal parts of the spectrum of ${(\Operator{H} - \sigma)}^{-1}$. It is one of the standard approaches for interior eigenpairs of \gls{mbl} systems~\cite{Yu_2016,Pietracaprina_2018,Luitz_2015} and has also been adapted to \glspl{mps}, resulting in \gls{simps}~\cite{Yu_2017}. In both cases, the bottleneck is the inversion. For full vectors, sparse LU factorizations of $\Operator{H} - \sigma$ suffer from heavy fill-in, so that memory limits the accessible system sizes. In \gls{simps}, the inverse is instead applied by solving linear systems iteratively, and these systems are ill-conditioned because the level spacing near~$\sigma$ is exponentially small. 
In addition, neither variant keeps the iteration on the low-rank manifold, as the full-vector version does not exploit the low-rank structure at all, and in \gls{simps}, applying $(\Operator{H} - \sigma)^{-1}$ increases the rank, so a rank-compression is necessary in each iteration.

Polynomial filtering avoids the inversion by replacing ${(\Operator{H} - \sigma)}^{-1}$ with $\Operator{P}(\Operator{H})$, where $\Operator{P}$ is a polynomial sharply peaked at~$\sigma$, for instance a smoothed \Chebyshev~expansion of the \Dirac~delta distribution $\delta(x - \sigma)$~\cite{Saad_2016, Pieper_2016, Weisse_2006}. Combined with block \Lanczos, as in \gls{polfed}~\cite{Sierant_2020, Pintar_2026}, this approach reaches system sizes comparable to shift-and-invert, with memory requirements that scale only linearly in~$\MLBDim$. However, it operates on full vectors and, again, does not exploit the low-rank structure of \gls{mbl} eigenstates.

Riemannian optimization on low-rank manifolds~\cite{Sato_2021, Absil_2010, Vandereycken_2012} addresses these issues. Search directions are computed in the tangent space of the manifold and mapped back onto it by a retraction, so every iterate is a low-rank matrix and the objective is minimized directly over the manifold. The rank constraint is thus part of the optimization itself rather than a correction applied afterwards. 
In~\cite{Krumnow_2021}, the trace of the block \Rayleigh~quotient is minimized in this way over the intersection of the \Stiefel~manifold with a manifold of fixed-rank matrices using the \RCG. The resulting eigenvalues are more accurate than those obtained by truncating the exact eigenvectors to the same rank, as in the truncated eigenspace method. However, the approach targets only extremal eigenpairs. Combining it with polynomial filtering would carry these advantages over to interior eigenpairs, which is what the study of \gls{mbl} requires.

\subsection{Contributions}

In this paper, we pursue this idea. We combine the \RCG~of~\cite{Krumnow_2021} with smoothed polynomial filtering, which yields the \PRCG. It approximates interior eigenpairs of real symmetric matrices while keeping all iterates on the low-rank manifold. Compared to~\cite{Krumnow_2021}, we improve the choice of the projection onto the tangent space of the low-rank manifold, as well as the search direction and backtracking algorithm of the \RCG. Furthermore, we propose a new termination condition for the \PRCG~that is robust with respect to the polynomial degree and to system parameters such as the system size. To demonstrate the effectiveness of the \PRCG~in approximating interior eigenpairs, and in particular their eigenvalues, we perform extensive numerical experiments on a one-dimensional disordered spin chain described by an \gls{mbl} \Hamiltonian. These experiments confirm the robustness of the termination condition and show that, with an informed initialization, the \PRCG~yields eigenvalues up to an order of magnitude more accurate than the truncated eigenspace method at the same rank, particularly for small disorder strengths or large numbers of eigenvalues.

\subsection{Outline}

The remainder of this paper is organized as follows. Section~\ref{sec:riemannian_cg_method} formulates the low-rank eigenvalue problem as an optimization problem on the intersection of the \Stiefel~manifold with a manifold of fixed-rank matrices. We then review the \RCG~introduced in~\cite{Krumnow_2021} and specify our choices of projection, retraction, search direction, and backtracking algorithm, including the improvements mentioned above. In Section~\ref{sec:polynomial}, we combine the \RCG~with a polynomial filter based on a smoothed \Chebyshev~expansion of the \Dirac~delta distribution, resulting in the \PRCG~for interior eigenpairs. There, we also propose the new termination condition. Section~\ref{sec:numerical_results} applies the \PRCG~to a one-dimensional disordered spin chain described by an \gls{mbl} \Hamiltonian. We examine how the required polynomial degree scales with different system parameters, test the robustness of the termination condition, and investigate the influence of the rank and of an informed initialization. Section~\ref{sec:conclusion} concludes with a discussion and directions for future work.

%% file: sections/riemannian_cg_method.tex
\section{\label{sec:riemannian_cg_method}Riemannian CG Method}

\subsection{\label{subsec:goal}Problem Setting}

We consider a real symmetric $mn \times mn$ matrix $\Matrix{H}$ --- for instance, the representation of the \Hamiltonian~of a many-body quantum system in a given operator basis --- and seek to compute the eigenspace associated with its smallest $p$ eigenvalues $\lambda_1, \ldots, \lambda_p$.

Using \KyFan's trace minimization principle, see~\cite{Fan_1949} or~\cite[Corollary~4.3.39]{Horn_2012}, we can achieve this by solving a trace minimization problem for $\Matrix{H}$, i.e.~the desired eigenspace~\footnote{In the case that $\lambda_p = \lambda_{p+1}$, the considered eigenspace is not unique and only one eigenspace is computed, which minimizes the cost function $f$ in Problem~\ref{prob:full_trace_problem}.} is spanned by an orthonormal basis given as the columns of the solution $\Matrix{X}$ to:

\begin{problem}\label{prob:full_trace_problem}
    Find $\Matrix{X} \in \RealnumbersMNandP$, which minimizes
    \begin{equation*}
        f(\Matrix{X}) = \CostFunction,
    \end{equation*}
    such that the columns of $\Matrix{X}$ are orthonormal, i.e.
    \begin{equation*}
        \Matrix{X}^\intercal \Matrix{X} = \PIdentity.
    \end{equation*}
\end{problem}

Once the solution $\Matrix{X}$ has been obtained, the $p$ lowest-lying eigenpairs can be recovered by further diagonalizing the $p \times p$ matrix $\Matrix{X}^\intercal \Matrix{H} \Matrix{X}$~\cite{Krumnow_2021}. Furthermore, as shown by \KyFan's trace minimization principle, the minimal value of $f$ is given by $\frac{1}{2} \sum_{i=1}^p \lambda_i$, confirming that Problem~\ref{prob:full_trace_problem} constitutes a minimization with regards to the eigenvalues of $\Matrix{H}$, see~\cite{Fan_1949} or~\cite[Corollary~4.3.39]{Horn_2012}.

In the following, instead of solving Problem~\ref{prob:full_trace_problem} in full generality, we impose the additional constraint that the matricizations $\Matrix{X}_1, \ldots, \Matrix{X}_p \in \RealnumbersMandN$ of the columns of the minimizer $\Matrix{X}$ are of low-rank, or, more restrictively, that they admit a shared low-rank column or row decomposition, as given by~\cite{Krumnow_2021}:

\begin{definition}\label{def:decomposition}
    Let $\Matrix{X} \in \RealnumbersMNandP$ with reshaped column vectors $\Matrix{X}_1, \ldots, \Matrix{X}_p \in \RealnumbersMandN$ and $r \leq \Min{m, n}$. Denote the matricizations of $\Matrix{X}$ with 
    \begin{equation*}
        \ColumnReshape{\Matrix{X}} = (\Matrix{X}_1 \ldots \Matrix{X}_p) \in \RealnumbersMandNP
    \end{equation*}
    and
    \begin{equation*}
        \RowReshape{\Matrix{X}} 
        = \begin{pmatrix}
            \Matrix{X}_1 \\ 
            \vdots \\ 
            \Matrix{X}_p
        \end{pmatrix}
        \in \RealnumbersMPandN.
    \end{equation*}
    We define the following decompositions of $\Matrix{X}$:
    \begin{enumerate}
        \item The rank-$r$ column decomposition is given by 
            \begin{equation*}
                \ColumnReshape{\Matrix{X}} = \Matrix{U} \Matrix{V}^\intercal = (\Matrix{U} \Matrix{V}_1^\intercal \ldots \Matrix{U} \Matrix{V}_p^\intercal), \label{eq:column_decomposition}
            \end{equation*} 
            with $\Matrix{U} \in \RealnumbersMandR$ and $\Matrix{V} \in \RealnumbersNPandR$. 
        \item Similarly, the rank-$r$ row decomposition is written as 
            \begin{equation*}
                \RowReshape{\Matrix{X}} = \Matrix{U} \Matrix{V}^\intercal = \begin{pmatrix}
                    \Matrix{U}_1 \Matrix{V}^\intercal \\ 
                    \vdots \\ 
                    \Matrix{U}_p \Matrix{V}^\intercal
                \end{pmatrix}, \label{eq:row_decomposition}
            \end{equation*} 
            with $\Matrix{U} \in \RealnumbersMPandR$ and $\Matrix{V} \in \RealnumbersNandR$. 
    \end{enumerate}
    The existence of such decompositions is given, if and only if 
    \begin{equation*}
        \Rank{\ColumnReshape{\Matrix{X}}} \leq r \qquad \text{or} \qquad \Rank{\RowReshape{\Matrix{X}}} \leq r,
    \end{equation*}
    and implies that the matrices $\Matrix{X}_1, \ldots, \Matrix{X}_p$ share either a common column or row space of rank $r$ spanned by $\Matrix{U}$ or $\Matrix{V}$. 
\end{definition}

Using this definition and considering the case of a rank-$r$ column decomposition~\footnote{The case of a rank-$r$ row decomposition is analogous.}, the restricted version of Problem~\ref{prob:full_trace_problem} is given as 

\begin{problem}\label{prob:constraint_trace_problem}
    For $r \leq \Min{m, np}$, find $\Matrix{X} \in \RealnumbersMNandP$ that minimizes
    \begin{equation*}
        f(\Matrix{X}) = \CostFunction,
    \end{equation*}
    such that the following constraints hold:
    \begin{gather*}
        \Matrix{X}^\intercal \Matrix{X} = \PIdentity, \\
        \Matrix{X} \text{ admits a rank-$r$ column decomposition.}
    \end{gather*}
\end{problem}

This type of problem appears, usually using an \gls{mps} or \gls{tt} representation, whenever the lowest-lying eigenstates and corresponding energies of a many-body \Hamiltonian~are sought, but the dimension of the corresponding \Hilbert~space renders a direct treatment computationally infeasible. In such settings, exploiting the low-rank structure of both the solution and the \Hamiltonian, for instance in the case of systems with \gls{mbl}, allows one to work in a drastically reduced subspace, making the problem computationally tractable without sacrificing too much of the relevant physical information. More specifically, the matrix form of this problem also arises in the context of the block extension of the \gls{dmrg} algorithm, in which a restricted formulation of the trace minimization problem for a local \Hamiltonian~is solved in each sweep step to simultaneously compute the lowest-lying eigenstates and corresponding energies of a quantum many-body system in an \gls{mps} or \gls{tt} formulation, see~\cite{Krumnow_2021} for more details.

Several approaches can be considered to find a solution to Problem~\ref{prob:constraint_trace_problem}. One natural choice is the aforementioned block \gls{dmrg} algorithm, which can be employed to solve an \gls{mps} or \gls{tt} formulation of the problem. However, as we are concerned with the matrix form of the problem here, we instead take as our reference solver the method of truncated eigenspaces (also referred to as the truncated eigenspace method), which is commonly used as a subsolver for the local minimization problems arising in the block \gls{dmrg} algorithm. One first solves Problem~\ref{prob:full_trace_problem}, i.e.~one computes a basis of the desired eigenspace without restricting the rank of the reshaped solution by using a standard solver, like the \Lanczos~or \Jacobi-\Davidson~method. Following that, a rank-$r$ column decomposition is applied to the full solution via a truncated \gls{svd}, which, after a necessary reorthogonalization, presents a solution to Problem~\ref{prob:constraint_trace_problem}.~\cite{Krumnow_2021}

This type of method has two drawbacks: Firstly, it is necessary to calculate the full solution in $\RealnumbersMNandP$, which is computationally prohibitive for large dimensions $m$ and $n$. Secondly, even though the truncated \gls{svd} $\Matrix{A}_r \in \RealnumbersMandN$ of rank $r$ of some matrix $\Matrix{A} \in \RealnumbersMandN$ constitutes an optimal approximation of rank $r$ in the \Frobenius~norm $\FNorm{\cdot}$, meaning that for all $\Matrix{\widehat{A}} \in \RealnumbersMandN$ of rank $r$:
\begin{equation*}
    \FNorm{\Matrix{A} - \Matrix{A}_r} \leq \FNorm{\Matrix{A} - \Matrix{\widehat{A}}},
\end{equation*}  
this optimality does not necessarily hold in terms of the cost function $f$, whose minimal value is directly connected to the eigenvalues of $\Matrix{H}$. Consequently, the truncated eigenspace method does not generally yield the optimal solution to Problem~\ref{prob:constraint_trace_problem}, as it effectively optimizes with regards to the eigenvectors of $\Matrix{H}$, rather than the corresponding eigenvalues.~\cite{Krumnow_2021}

\subsection{\label{subsec:setting}Riemannian Geometry}

The downsides of the method of truncated eigenspaces motivate the consideration of an alternative ansatz, which makes use of the low-rank structure of Problem~\ref{prob:constraint_trace_problem} and tries to optimize the solution with regards to the cost function $f$, and not the \Frobenius~norm. This can be achieved, as described in~\cite{Krumnow_2021}, by first rewriting Problem~\ref{prob:constraint_trace_problem} from a constrained optimization problem in \Euclidean~space $\RealnumbersMNandP$ into an unconstrained optimization problem on a \Riemannian~manifold $\NManifold$, which absorbs the orthogonality and low-rank constraints, and then solving it using a line search method on $\NManifold$ with cost function $f$, called the \RCG. This way, the orthogonality and low-rank constraints are automatically satisfied throughout the optimization, since each iterate lives on the manifold $\NManifold$ by construction, and the cost function $f$ is optimized directly --- in contrast to the method of truncated eigenspaces, which first ignores the rank constraint and then recovers it via a subsequent \gls{svd} truncation.

The unconstrained trace minimization problem on $\NManifold$ can be written as follows:
\begin{problem}\label{prob:manifold_trace_problem}
    For $r \leq \Min{m, np}$, find $\Matrix{X} \in \NManifold$, which minimizes
    \begin{equation*}
        f(\Matrix{X}) = \CostFunction.
    \end{equation*}
\end{problem}

The manifold in question can be written as the intersection
\begin{equation*}
    \NManifold = \SManifold \cap \MManifold,
\end{equation*}
where 
\begin{equation*}
    \SManifold = \St = \left\{\Matrix{X} \in \RealnumbersMNandP: \Matrix{X}^\intercal \Matrix{X} = \PIdentity\right\}
\end{equation*}
denotes the \Stiefel~manifold and enforces the orthogonality constraint, while 
\begin{equation*}
    \MManifold = \left\{\Matrix{X} \in \RealnumbersMNandP: \Rank{\ColumnReshape{\Matrix{X}}} = r\right\}
\end{equation*}
is (isomorphic to) a fixed-rank matrix manifold and absorbs the low-rank constraint. Both $\SManifold$ and $\MManifold$ are known to be smooth embedded submanifolds of the \Euclidean~space $\RealnumbersMNandP$.~\cite{Krumnow_2021}

\begin{figure}[htbp]
    \centering

    \includegraphics{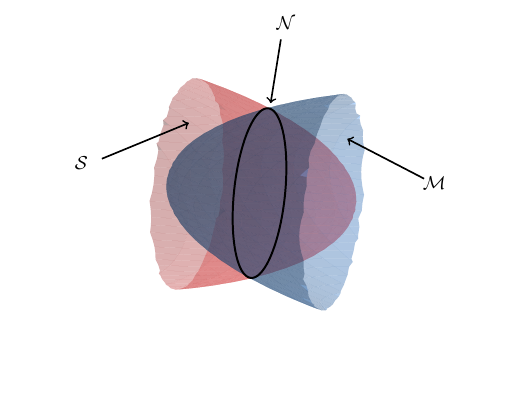}
    
    \vspace{-4em}

    \includegraphics{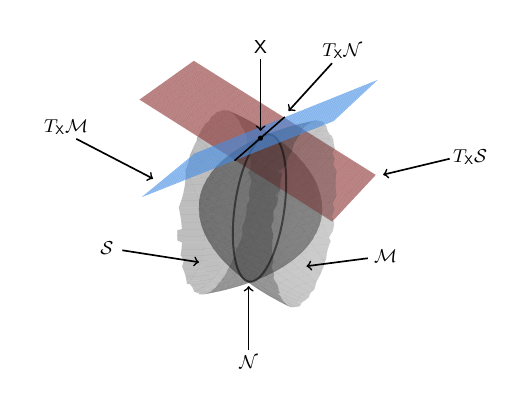}

    \caption{Illustration of two intersecting manifolds and their tangent spaces at a point.~\textbf{Top:} Manifolds $\mathcal{S}$ and $\mathcal{M}$ intersecting along the submanifold $\mathcal{N}$.~\textbf{Bottom:} Tangent spaces $T_\Matrix{X}\mathcal{S}$ and $T_\Matrix{X}\mathcal{M}$ at a point $\Matrix{X} \in \mathcal{N}$, whose intersection yields the tangent space $T_\Matrix{X}\mathcal{N}$ of the intersection manifold.}\label{fig:intersecting_manifolds}
\end{figure}

From~\cite[Proposition~3.1]{Krumnow_2021} and~\cite[Example~3.6]{Sato_2021} the following properties for $\NManifold$ hold (see Figure~\ref{fig:intersecting_manifolds}):
\begin{proposition}
    The set $\NManifold$ is an embedded submanifold of $\RealnumbersMNandP$ and the tangent space for any $\Matrix{X} \in \NManifold$ equals the intersection of the tangent spaces of $\SManifold$ and $\MManifold$: $\Tangent{N} = \Tangent{S} \cap \Tangent{M}$. Furthermore, $\NManifold$ constitutes a \Riemannian~manifold, which is equipped with the standard \Riemannian~metric of $\RealnumbersMNandP$, defined as the \Frobenius~inner product $\FInner{\Matrix{A}}{\Matrix{B}} = \Trace{\Matrix{A}^\intercal \Matrix{B}}$ for $\Matrix{A}, \Matrix{B} \in \RealnumbersMNandP$, and the \Frobenius~norm $\FNorm{\Matrix{A}} = \sqrt{\Trace{\Matrix{A}^\intercal \Matrix{A}}}$.
\end{proposition}

To define a line search method on $\NManifold$ it is necessary to first consider the \Riemannian~gradient of $f$ at $\Matrix{X} \in \NManifold$, given by
\begin{equation*}
    \RGradient f(\Matrix{X}) = \NProjection(\Gradient f(\Matrix{X})) = \NProjection(\Matrix{H}\Matrix{X}),
\end{equation*}
where $\NProjection: T_{\Matrix{X}} \RealnumbersMNandP \to \Tangent{N}$ is the orthogonal projection onto the tangent space of $\NManifold$ at $\Matrix{X}$. 

The orthogonal projection on $\NManifold$ directly relates to the ones on $\SManifold$ and $\MManifold$, as shown in~\cite[Proposition~3.2]{Krumnow_2021}:
\begin{proposition}\label{prop:projection} 
    Let $\Matrix{X} \in \NManifold$, the orthogonal projection onto the tangent space $\Tangent{N}$ is given by the composition of the orthogonal projections onto the individual tangent spaces of $\SManifold$ and $\MManifold$, in any order:
    \begin{equation*}
        \Projection_{\Tangent{N}} = \Projection_{\Tangent{S}} \circ \Projection_{\Tangent{M}} = \Projection_{\Tangent{M}} \circ \Projection_{\Tangent{S}}.
    \end{equation*}
\end{proposition} 

Next, the retraction on $\NManifold$, which is needed to ensure that each iterate $\Matrix{X}_k$ of the \RCG~stays on the manifold, is defined as follows, see~\cite[Proposition 3.3]{Krumnow_2021} and~\cite{Zielinski_1995}:
\begin{proposition}\label{prop:retraction}
    Let $\MRetraction$ denote any retraction for the manifold $\MManifold$ and $\Projection_{\SManifold}$ the metric projection of $\Matrix{Z} \in \RealnumbersMNandP$ on the manifold $\SManifold$. Then for any $\Matrix{X} \in \NManifold$ and $\Matrix{\xi} \in \Tangent{N}$,
    \begin{equation*}
        \NRetraction_{\Matrix{X}}(\Matrix{\xi}) = \Projection_{\SManifold}(\MRetraction_{\Matrix{X}}(\Matrix{\xi}))
    \end{equation*}
    defines a retraction on $\NManifold$. The metric projection $\Projection_{\SManifold}$ of $\Matrix{Z}$ can be obtained from the orthogonal factor of the polar decomposition, which factorizes $\Matrix{Z}$ into an orthogonal matrix and a positive semi-definite symmetric matrix.
\end{proposition}

Lastly, we choose the vector transport on the manifold as in~\cite{Krumnow_2021}: Consider the horizontal space of the \Grassmannian~$\Grass(mn, p) = \SManifold \setminus \Complexity{p}$, with $\Complexity{p}$ denoting the space of $p \times p$ dimensional real orthogonal matrices, defined for $\Matrix{X} \in \NManifold$ by 
\begin{equation*}
    \Horizontal_{\Matrix{X}} \Grass(mn, p) = \left\{\Matrix{\xi} \in \RealnumbersMNandP: \Matrix{\xi}^\intercal \Matrix{X} = 0\right\} \subset \Tangent{S},
\end{equation*} 
with the orthogonal projection
\begin{equation*}
    \Projection_{\Horizontal_{\Matrix{X}} \Grass(mn, p)}(\Matrix{\xi}) = (\PIdentity - \Matrix{X} \Matrix{X}^\intercal) \Matrix{\xi},
\end{equation*}
for $\Matrix{\xi} \in \Tangent{S}$. With this, the vector transport of $\NManifold$ is given by
\begin{equation*}
    \VectorTransport^{\NManifold}_{\Matrix{X}, \Matrix{\xi}}(\Matrix{\eta}) = \Projection_{\Horizontal_{\Matrix{X}} \Grass(mn, p)}\left(\Projection_{T_{\NRetraction_{\Matrix{X}}(\Matrix{\xi})} \NManifold}(\Matrix{\eta})\right).\label{eq:vector_transport}
\end{equation*}

\subsection{\label{subsec:defining_operators}Projection and Retraction Operators}

To define the \RCG~on the intersection manifold $\NManifold$, specific choices must be made for the orthogonal projection onto the tangent space as well as the retraction onto the manifold. 

As seen in Proposition~\ref{prop:projection}, it is possible to define the orthogonal projection $\Projection_{\Tangent{N}}$ onto the tangent space of $\NManifold$ at $\Matrix{X} \in \NManifold$, by coupling orthogonal projections $\Projection_{\Tangent{S}}$ and $\Projection_{\Tangent{M}}$ onto the tangent spaces of the \Stiefel~manifold $\SManifold$ and the low-rank manifold $\MManifold$. 

For $\Matrix{U} \in \SManifold$ the tangent space for $\SManifold$ at $\Matrix{U}$ is given by
\begin{equation*}
    T_{\Matrix{U}} \SManifold = \left\{\Matrix{Z} \in \RealnumbersMNandP: \Matrix{Z}^\intercal \Matrix{U} = -\Matrix{U}^\intercal \Matrix{Z}\right\},
\end{equation*}
while for $\Matrix{Z} \in \RealnumbersMNandP$
\begin{equation*}
    \Projection_{T_{\Matrix{U}} \SManifold}(\Matrix{Z}) = \Matrix{Z} - \frac{1}{2} \Matrix{U} \Matrix{U}^\intercal \Matrix{Z} - \frac{1}{2} \Matrix{U} \Matrix{Z}^\intercal \Matrix{U}
\end{equation*}
defines an orthogonal projection onto $T_{\Matrix{U}} \SManifold$.~\cite{Krumnow_2021} 

Using the truncated \gls{svd} of rank $r$ of $\Matrix{X} \in \MManifold$
\begin{equation*}
    \ColumnReshape{\Matrix{X}} = \Matrix{U}_r \Matrix{\Sigma}_r V_r^\intercal,\label{eq:rep_truncated_1}
\end{equation*}
where $\Matrix{U}_r \in \RealnumbersMandR$ and $\Matrix{V}_r \in \RealnumbersNPandR$ are orthogonal matrices, while $\Matrix{\Sigma}_r \in \RealnumbersRandR$ is a diagonal matrix with positive diagonal entries, the low-rank tangent space at $\Matrix{X}$ is given, according to~\cite{Absil_2015}, as~\footnote{The reshape operation $\FullReshape{\Matrix{X}}$ transforms an $m \times np$-matrix $\Matrix{X}$, formed by $p$ horizontal blocks $\Matrix{X}_1, \dots, \Matrix{X}_p \in \mathbb{R}^{m \times n}$, into an $mn \times p$ matrix by vectorizing each block and arranging the resulting vectors as columns:
\begin{equation*}
    \FullReshape{\Matrix{X}} = (\Vector{\Matrix{X}_1} \dots \Vector{\Matrix{X}_p}),
\end{equation*}
where $\Vector{\Matrix{X}_i}$ denotes the column-wise vectorization of $\Matrix{X}_i$ for $i = 1, \dots, p$.}:
\begin{align*}
    \Tangent{\mathcal M} = \Bigl\{&\FullReshape{\Matrix{U}_r \Matrix{\dot{\Sigma}} \Matrix{V}_r^\intercal + \Matrix{U}_p \Matrix{V}_r^\intercal + \Matrix{U}_r \Matrix{V}_p^\intercal}: \\
    &\Matrix{\dot{\Sigma}} \in \RealnumbersRandR, \Matrix{U}_p \in \RealnumbersMandR, \Matrix{U}_r^\intercal \Matrix{U}_p = 0, \\
    &\Matrix{V}_p \in \RealnumbersNPandR, \Matrix{V}_r^\intercal \Matrix{V}_p = 0\Bigr\}.\label{eq:rep_truncated_2}
\end{align*}
The orthogonal projection of $\Matrix{Z} \in \RealnumbersMNandP$ onto $\Tangent{\mathcal M}$ can then be written as
\begin{equation*}
    \ColumnReshape{\MProjection(\Matrix{Z})} = \Matrix{U}_r \Matrix{\dot{\Sigma}} \Matrix{V}_r^\intercal + \Matrix{U}_p \Matrix{V}_r^\intercal + \Matrix{U}_r \Matrix{V}_p^\intercal, 
\end{equation*}
with
\begin{align*}
    \Matrix{\dot{\Sigma}} &= \Matrix{U}_r^\intercal \ColumnReshape{\Matrix{Z}} \Matrix{V}_r \\
    \Matrix{U}_p &= (\MIdentity - \Matrix{U}_r \Matrix{U}_r^\intercal)\ColumnReshape{\Matrix{Z}} \Matrix{V}_r \\
    \Matrix{V}_p &= (\NPIdentity - \Matrix{V}_r \Matrix{V}_r^\intercal){(\ColumnReshape{\Matrix{Z}})}^\intercal \Matrix{U}_r.
\end{align*}

From a theoretical perspective, our approach and that of~\cite{Krumnow_2021} are equivalent, as one can explicitly show that both define the same tangent space and orthogonal projection. The distinction lies in computation: our method requires only truncated \glspl{svd} of $\Matrix{X}$ and $\Matrix{Z}$, whereas~\cite{Krumnow_2021} relies on full \glspl{svd} of both matrices, making our formulation more efficient.

Proposition~\ref{prop:retraction} shows that the retraction $\NRetraction_{\Matrix{X}}$ on $\NManifold$ for $\Matrix{X} \in \NManifold$ is given by the composition of the metric projection $\Projection_{\SManifold}$ on $\SManifold$ and any retraction $\MRetraction_{\Matrix{X}}$ on $\MManifold$. While the metric projection of $\Matrix{Z} \in \RealnumbersMNandP$ on the \Stiefel~manifold is given as the orthogonal factor of a polar decomposition, the orthographic retraction
\begin{equation*}
    \MRetraction_{\Matrix{X}}(\Matrix{Z}) = \Matrix{X} + \Matrix{Z} + \FullReshape{\Matrix{U}_p {\Matrix{\Sigma} + \Matrix{\dot{\Sigma}}}^{-1} \Matrix{V}_p^\intercal}
\end{equation*}
is used to contract $\Matrix{X}+\Matrix{Z}$ back onto the low-rank manifold and coincides with the choice made in~\cite{Krumnow_2021}.

\subsection{\label{subsec:defining_method}Riemannian CG (RCG) Method}

The \RCG~aims to solve Problem~\ref{prob:manifold_trace_problem} by iteratively updating a current point $\Matrix{X}_k \in \NManifold$ along a search direction $\Matrix{\eta}_k \in \Tangent{N}$ with step length $t_k > 0$ according to
\begin{equation}
    \Matrix{X}_{k+1} = \NRetraction_{\Matrix{X}_k}(t_k \Matrix{\eta}_k),\label{eq:rcg_update}
\end{equation}
where the retraction $\NRetraction_{\Matrix{X}_k}$ ensures that the next iterate $\Matrix{X}_{k+1}$ remains on the manifold $\NManifold$.~\cite{Krumnow_2021}

For a current point $\Matrix{X}_k \in \NManifold$ with \Riemannian~gradient $\RGradient{f}(\Matrix{X}_k)$, former search direction $\Matrix{\eta}_{k-1} \in \NTangent{\Matrix{X}_{k-1}}$, former step length $t_{k-1}$, and some $\beta_k > 0$, the new search direction of the \RCG~on $\NManifold$ is defined by
\begin{equation*}
    \Matrix{\eta}_{k} = -\RGradient{f}(\Matrix{X}_k) + \beta_k \VectorTransport^{\NManifold}_{\Matrix{X}_{k-1}, t_{k-1}\Matrix{\eta}_{k-1}}(\Matrix{\eta}_{k-1}) \in \NTangent{\Matrix{X}_{k}},
\end{equation*}
where we choose $\beta_k$ according to \Liu~and \Storey~\cite[Chapter~4.2]{Sato_2021}, and in difference to~\cite{Krumnow_2021}, as
\begin{equation*}
    \beta_k = \frac{\FInner{\Matrix{g}_k}{\Matrix{y}_k}}{\FInner{-\Matrix{g}_{k-1}}{\Matrix{\eta}_{k-1}}},\label{eq:liu_storey}
\end{equation*}
with $\Matrix{g}_k = \RGradient{f}(\Matrix{X}_k)$ and $\Matrix{y}_k = \Matrix{g}_k - \VectorTransport^\NManifold_{\Matrix{X}_{k}, t_{k-1}\Matrix{\eta}_{k-1}}(\Matrix{g}_{k-1})$. 

Following this, we need to determine an appropriate step length $t_k > 0$ in Equation~\ref{eq:rcg_update}. This, however, is more involved than computing the search direction, as it cannot be done exactly and necessitates the use of a backtracking algorithm to ensure that $t_k$ satisfies the \Armijo~condition~\cite{Sato_2021}. 

In the following, we use an adaptive backtracking procedure, proposed in~\cite{Cavalcanti_2025}. Even though this scheme was introduced for line search methods on \Euclidean~spaces, an adaptation to the \Riemannian~case is straightforward: Consider a current position $\Matrix{X}_k \in \NManifold$ with search direction $\Matrix{\eta}_k \in \NTangent{\Matrix{X}_k}$. The step length $t_k > 0$ is then supposed to satisfy the \Armijo~condition with $0 < c < 1$, therefore 
\begin{equation}
    \begin{aligned}
        f(\Retraction^{\NManifold}_{\Matrix{X}_k}(t_k \Matrix{\eta}_k)) \leq f(\Matrix{X}_k) + c t_k \FInner{\RGradient f(\Matrix{X}_k)}{\Matrix{\eta}_k} \\
        \Rightarrow v(t_k) \coloneqq \frac{f(\Retraction^{\NManifold}_{\Matrix{X}_k}(t_k \Matrix{\eta}_k)) -  f(\Matrix{X}_k)}{c t_k \FInner{\RGradient f(\Matrix{X}_k)}{\Matrix{\eta}_k}} \geq 1.
    \end{aligned}\label{eq:armijo_riemann_new}
\end{equation}
Instead of using a constant $\rho \in (0, 1)$ to decrease $t_k$, starting at some initial step length $\alpha_0 > 0$ until Equation~\ref{eq:armijo_riemann_new} holds, one uses a function $\hat{\rho}: \Realnumbers_+ \to (0, 1)$ defined with $\epsilon > 0$ as 
\begin{equation*}
    \hat{\rho}(v(t_k)) \coloneqq \Max{\epsilon, \rho \frac{1-c}{1-c v(t_k)}},
\end{equation*}
which takes into account, how much Equation~\ref{eq:armijo_riemann_new} is violated, see Algorithm~\ref{alg:backtracking_adaptive_riemann}. 

This approach was observed to lead to far fewer iterations of the backtracking in each step of the line search than for the standard backtracking procedure used in~\cite{Krumnow_2021}, which relies on a fixed parameter $\rho$.

\begin{algorithm}[H]
\caption{Adaptive backtracking algorithm}
\begin{algorithmic}[1]
\Require~Current position $\Matrix{X}_k \in \NManifold$, search direction $\Matrix{\eta}_k \in T_{\Matrix{X}_k}\NManifold$, initial guess $\alpha_0 > 0$, and parameters $c, \rho \in (0, 1), \epsilon > 0$
\Ensure~Step length $t_k > 0$ satisfying the \Armijo~condition (see Equation~\ref{eq:armijo_riemann_new})
\State~Set $t \coloneqq \alpha_0$
\While{$v(t_k) < 1$} 
    \State~Set $t = \hat{\rho}(v(t_k)) t$
\EndWhile
\State~Set $t_k \coloneqq t$
\end{algorithmic}\label{alg:backtracking_adaptive_riemann}
\end{algorithm}

Next, the initial step length $\alpha_0$ in the adaptive backtracking procedure needs to be specified. In~\cite{Krumnow_2021} the choice $\alpha_0 = 1$ was made, which is a common choice for line search methods on \Euclidean~spaces. In this work, the initial step length is chosen as the step length of the last iteration scaled by a factor of two, i.e $\alpha_0 = 2 t_{k-1}$, with $\alpha_0 = 1$ for the first iteration, as this takes into account the history of the model and was observed to be more likely to be close to the optimal step length, enabling us to skip large parts of the backtracking procedure. 

Moreover, the constants in Equation~\ref{eq:armijo_riemann_new} are chosen to be $c = 0.5$, $\rho = 0.5$ and $\epsilon = 0.01$. In the literature, smaller values for the parameter $c$ in the \Armijo~condition are commonly recommended, typically around $c = 10^{-4}$, to enforce stricter decrease and strengthen convergence guarantees~\cite[Chapter~3.1]{Nocedal_1999}. In the present context, however, such values caused convergence difficulties. A larger value of $c = 0.5$ was therefore adopted to ensure stable convergence across all tested configurations, contrary to the choice in~\cite{Krumnow_2021}, which was $c = 10^{-4}$. This coincides with the value originally chosen in~\cite{Armijo_1966}.

Using our choices for the operators and line search parameters, the \RCG~on the manifold $\NManifold$ to solve Problem~\ref{prob:manifold_trace_problem} can be formulated as shown in Algorithm~\ref{alg:riemannian_cg_method}, using the \Frobenius~norm of the \Riemannian~gradient at the next iterate for the termination condition with termination tolerance $\epsilon$.

\begin{algorithm}[H]
\caption{\RCG} 
\begin{algorithmic}[1]
\Require~Matrix $\Matrix{H}$, cost function $f$, initial point $\Matrix{X}_0 \in \NManifold$, backtracking parameters $c, \rho \in (0, 1)$ and $\epsilon > 0$, and termination tolerance $\epsilon > 0$ 
\Ensure~Approximate solution $\Matrix{X}_{k+1} \in \NManifold$ to Problem~\ref{prob:manifold_trace_problem}
\For{$k = 0, 1, 2, \ldots$} 
    \State~Compute the \Riemannian~gradient $\RGradient f(\Matrix{X}_k) = \Projection_{T_{\Matrix{X}_k}\NManifold}(\Matrix{H}\Matrix{X}_k)$.
    \State~Compute $\beta_k \coloneqq \frac{\FInner{\Matrix{g}_k}{\Matrix{y}_k}}{\FInner{-\Matrix{g}_{k-1}}{\Matrix{\eta}_{k-1}}}$, with $\Matrix{g}_k = \RGradient{f}(\Matrix{X}_k)$ and $\Matrix{y}_k = \Matrix{g}_k - \VectorTransport^\NManifold_{\Matrix{X}_{k}, t_{k-1}\Matrix{\eta}_{k-1}}(\Matrix{g}_{k-1})$.  
    \State~Compute the search direction $\Matrix{\eta}_{k} = -\RGradient{f}(\Matrix{X}_k) + \beta_k \VectorTransport^{\NManifold}_{\Matrix{X}_{k-1}, t_{k-1}\Matrix{\eta}_{k-1}}(\Matrix{\eta}_{k-1}) \in \NTangent{\Matrix{X}_{k}}$.
    
    \If{$\Matrix{\eta}_k$ is not a descent direction, i.e.~$\RGradient{f}(\Matrix{X}_k)\Matrix{\eta}_k \geq 0$}
        \State~Set $\beta_k = 0$.
        \State~Compute a new search direction $\Matrix{\eta}_{k} = -\RGradient{f}(\Matrix{X}_k)$.
    \EndIf
    
    \State~Set the initial step length using the step length of the last iteration $\alpha_0 = 2 t_{k-1}$.
    
    \State~Set $t_k \coloneqq \alpha_0$
    
    \While{$v(t_k) \coloneqq \frac{f(\Retraction^{\NManifold}_{\Matrix{X}_k}(t_k \Matrix{\eta}_k)) -  f(\Matrix{X}_k)}{c t_k \FInner{\RGradient f(\Matrix{X}_k)}{\Matrix{\eta}_k}} < 1$} 
        \State~Set $t_k = \Max{\epsilon, \rho \frac{1-c}{1-c v(t_k)}} t_k$.
    \EndWhile

    \State~Update the current position $\Matrix{X}_{k+1} = \NRetraction_{\Matrix{X}_k}(t_k \Matrix{\eta}_k)$.
    
    \If{$\FNorm{\RGradient{f}(\Matrix{X}_{k+1})} < \epsilon$} 
        \State~Stop the algorithm with iterate $\Matrix{X}_{k+1}$.
    \EndIf
\EndFor
\end{algorithmic}\label{alg:riemannian_cg_method}
\end{algorithm}

While a variety of initialization strategies of the \RCG~can be employed, we focus on three representative approaches. The first is the random initialization, where an initial point $X_0$ is sampled uniformly (or according to a prescribed distribution) on the manifold $\NManifold$. Although this strategy entails minimal computational overhead, it generally leads to an increased number of line search iterations, as it does not exploit any problem-specific structure.

A slightly more sophisticated strategy, here called randomized subspace initialization, performs a small number of iterations of a randomized subspace method~\cite[Algorithm~4.4]{Halko_2011}, followed by a retraction onto the manifold to ensure that the resulting $X_0$ lies on $\NManifold$. Although oversampling is typically employed in such methods, we observed that it does not reduce the number of iterations of the \RCG. In fact, the subsequent enforcement of the low-rank constraint on the additional columns tends to offset any potential gains from the oversampling.

Lastly, a so-called informed initialization can be employed by using the output of the truncated eigenspace method as the initial point $X_0$ for the \RCG. In this setting, the \RCG~is no longer used primarily as a solver, but rather as an optimizer that refines an already structured solution with regards to the cost function $f$.

%% file: sections/polynomial_filter.tex
\section{\label{sec:polynomial}Polynomial Filtering}

\subsection{\label{subsec:idea}General Idea}

Rather than focusing on the subspace associated with the smallest eigenvalues $\lambda_1, \ldots, \lambda_p$ of the self-adjoint operator $\Operator{H}$, one may instead target the eigenspace corresponding to interior eigenvalues of the spectrum close to some value $\sigma$. 

\begin{figure}[htbp]
    \centering
    \begin{minipage}[t]{0.49\columnwidth}
        \centering
        \includegraphics{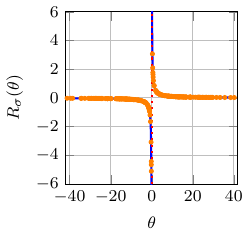}
    \end{minipage}\hfill
    \begin{minipage}[t]{0.49\columnwidth}
        \centering
        \includegraphics{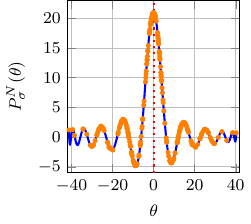}
    \end{minipage}
    \caption{Scalar-valued spectral transformations for the shift-and-invert approach (left) and the \gls{prcg} method (right), together with the eigenvalues of a system exhibiting \gls{mbl} as described by Equation~\ref{eq:mlb_hamiltonian} for $L = 10$, $W = 15$, $\sigma = 0$, and $N = 20$.}\label{fig:spectral_transformation}
\end{figure}

A well known approach to solve this is the shift-and-invert strategy, which applies a \Lanczos~method or subspace iteration to the transformed matrix $\Matrix{H} \mapsto \Matrix{R}_{\sigma}(\Matrix{H}) = {(\Matrix{H} - \sigma\MNIdentity)}^{-1}$. As the extremal eigenvalues of the transformed matrix correspond to the ones of $\Matrix{H}$ closest to $\sigma$, see the left panel of Figure~\ref{fig:spectral_transformation}, this approach is able to converge towards the desired eigenspace.~\cite{Saad_2016}

While this works well for smaller dimensions, for larger system sizes it might be numerically prohibitive due to the need for a factorization of the matrix ${(\Matrix{H} - \sigma\MNIdentity)}^{-1}$. Therefore, instead of relying on this expensive transformation, we replace it by a matrix-valued polynomial filter $\Matrix{P}_{\sigma}^{N}(\Matrix{H})$ of degree $N$, which is designed to amplify the eigenvalues of $\Matrix{H}$ closest to $\sigma$ while suppressing the rest of the spectrum, see the right panel of Figure~\ref{fig:spectral_transformation}.~\cite{Sierant_2020} 

Then, as before, we utilize some underlying structures of the wanted eigenspace $\Matrix{X} \in \RealnumbersMNandP$ and impose a low-rank constraint, e.g.~when considering a system with \gls{mbl}, leading to a constrained optimization problem similar to Problem~\ref{prob:constraint_trace_problem}, with modified cost function
\begin{equation}
    f_{\Matrix{P}}(\Matrix{X}) = \PCostFunction. \label{eq:pcost}
\end{equation}

Using the same arguments as in Section~\ref{subsec:setting}, we rewrite the constrained optimization problem with cost function $f_{\Matrix{P}}$ as an unconstrained optimization problem on the \Riemannian~manifold $\NManifold$ with the same cost function. We then apply a line search method on $\NManifold$, in this case the \RCG, to solve for an $\Matrix{X} \in \NManifold$, which minimizes $f_{\Matrix{P}}$. This results in a basis of the eigenspace related to the interior eigenvalues of $\Matrix{H}$ closest to $\sigma$ which adheres to our low-rank constraint. We will refer to this procedure as the \PRCG.

It is to note that, while the above factorization of ${(\Matrix{H} - \sigma\MNIdentity)}^{-1}$ in the shift-and-invert method leads to a loss of any sparsity patterns that might exist within $\Matrix{H}$, as long as the polynomial $\Matrix{P}_{\sigma}^{N}(\Matrix{H})$ is never explicitly formed and only evaluations of the form $\Matrix{P}_{\sigma}^N(\Matrix{H})\Matrix{X}$ are computed in Equation~\ref{eq:pcost}, we can ensure that the structure of $\Matrix{H}$ remains intact and is fully utilized. Moreover, we can optimize these evaluations by splitting them into independent multiplications over the columns of $\Matrix{X}$, such that the matrix-vector multiplications can be parallelized.~\cite{Sierant_2020}

\subsection{\label{subsec:delta}Dirac-Delta Distribution}

As described prior, the purpose of the matrix-valued polynomial filter $\Matrix{P}_{\sigma}^{N}(\Matrix{H})$ is to enhance the eigenvalues of $\Matrix{H}$ in the immediate vicinity of $\sigma$, while attenuating the remainder of the spectrum, to ensure that the \PRCG~converges toward the desired eigenspace, without being affect by directions associated with unwanted eigenvalues.

To achieve this, we will use a \Chebychev~polynomial approximation of the \Dirac-delta distribution centered at $\sigma$ as the polynomial filter, as was done in~\cite{Saad_2016} and~\cite{Sierant_2020}. While the \Dirac-delta distribution is informally defined as
\begin{equation*}
    \delta(\theta-\sigma) = \begin{cases} 
                    0 & \theta \neq \sigma, \\ 
                    \infty & \theta = \sigma,
                \end{cases}
    \quad \text{with} \quad \int_{-\infty}^{\infty} \delta(\theta-\sigma) \, dx = 1,
\end{equation*}
its \Chebychev~series is known to result in a \Gaussian-like peak near $\sigma$, whose width is controlled by the degree $N$ (see Figures~\ref{fig:spectral_transformation} (right) and~\ref{fig:degree})~\cite{Weisse_2006}. By tuning $N$, we can thus selectively amplify the targeted spectral region while suppressing the rest of the spectrum.

To this end, the spectrum of $\Matrix{H}$ and the parameter $\sigma$ are rescaled to the interval $[-1,1]$ by
\begin{align*}
    \Matrix{\widetilde{H}} &= \frac{2 \Matrix{H} - (\lambda_{\max} + \lambda_{\min}) \MNIdentity}{\lambda_{\max} - \lambda_{\min}}, \\
    \tilde{\sigma} &= \frac{2 \sigma - (\lambda_{\max} + \lambda_{\min})}{\lambda_{\max} - \lambda_{\min}},
\end{align*}
where $\lambda_{\min}$ and $\lambda_{\max}$ denote the smallest and largest eigenvalues of $\Matrix{H}$, which can both be computed using the \RCG, respectively~\footnote{The \RCG~can be used to compute the eigenspace of $\Matrix{H}$ related to the $p$ largest eigenvalues with low-rank constraint by switching the sign of the cost function in Problem~\ref{prob:manifold_trace_problem}.}.

Using this, the matrix-valued \Chebychev~expansion of degree $N$ for the \Dirac-delta distribution centered at $\sigma$ can be written as
\begin{equation}
    \Matrix{P}_{\sigma}^N(\Matrix{H}) = \sum_{j=0}^{N} c^{\tilde{\sigma}}_{j} \Matrix{T}_j(\Matrix{\widetilde{H}}), \label{eq:polynomial_expansion}
\end{equation}
where $\Matrix{T}_j$ denotes the $j$-the matrix-valued \Chebyshev~polynomial of the first kind, given recursively for $\Matrix{G} \in \RealnumbersMNandMN$ by
\begin{equation}
\begin{aligned}
    \Matrix{T}_0(\Matrix{G}) &= \MNIdentity, \\
    \Matrix{T}_1(\Matrix{G}) &= \Matrix{G}, \\
    \Matrix{T}_{j+1}(\Matrix{G}) &= 2 \Matrix{G} \Matrix{T}_j(\Matrix{G}) - \Matrix{T}_{j-1}(\Matrix{G}),
\end{aligned}\label{eq:chebychev_polynomials}
\end{equation}
with corresponding coefficients 
\begin{equation*}
    c^{\tilde{\sigma}}_j = \sqrt{4 - 3 \delta_{0, j}} \cos{(j \arccos{\tilde{\sigma}})}.
\end{equation*}

For efficient numerical evaluation, we employ the \Clenshaw~algorithm~\cite{Clenshaw_1955}, which is both more stable and computationally superior to the direct summation in Equation~\ref{eq:chebychev_polynomials} for high-degree \Chebyshev~series.

\subsection{\label{subsec:oscillations}Oscillations and Smoothing}

\begin{figure}[htbp]
    \centering
    \includegraphics{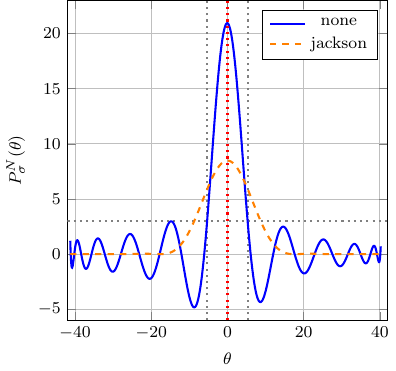}
    \caption{Comparison of the scalar-valued \Chebychev~polynomial approximation of the \Dirac-delta distribution centered at $\sigma = 0$ with (\texttt{jackson}) and without jackson smoothing (\texttt{none}) for $N = 20$. The dotted grey lines indicate both the height of the secondary maxima and the region beyond which the unsmoothed filter begins to amplify parts of the spectrum away from $\sigma$, rendering it ineffective.}\label{fig:smoothing}
\end{figure}

The series expansion of discontinuous functions, like the \Dirac~delta distribution, produces oscillations around the discontinuities called \Gibbs~oscillations~\cite{Saad_2016}. This leads to secondary maxima away from the main peak centered at $\sigma$, which become problematic once the main peak drops below their height, as parts of the spectrum away from $\sigma$ then get amplified more than the targeted region, potentially preventing the \PRCG~from converging to the targeted eigenspace, see Figure~\ref{fig:smoothing}.

To ensure proper convergence of our method, we dampen these oscillations by introducing smoothing coefficients $g^{N}_{j}$ that progressively attenuate higher-degree terms, replacing Equation~\ref{eq:polynomial_expansion} with
\begin{equation*}
    \Matrix{P}^{N}_{\sigma}(\Matrix{H}) = \sum_{j=0}^{N} g^{N}_{j} c^{\tilde{\sigma}}_{j} \Matrix{T}_j(\Matrix{\widetilde{H}}).
\end{equation*}

A particularly effective choice, which will be used in the following, is the \Jackson~smoothing~\cite{Saad_2016} with corresponding coefficients $g^{N}_{j}$ given, with $\alpha_k = \frac{\pi}{N+2}$, by
\begin{equation*}
    g^{N}_{j} = \frac{\sin{((j+1)\alpha_k)}}{(N+2)\sin(\alpha_k)} + \left(1 - \frac{j+1}{N+2}\right)\cos{(j\alpha_k)}.
\end{equation*}

However, since \Jackson~smoothing not only dampens oscillations but also broadens and rescales the peak (see Figure~\ref{fig:smoothing}), larger polynomial degrees $N$ are required to achieve the same level of spectral filtering as in the unsmoothed case.~\cite{Weisse_2006}

\subsection{\label{subsec:automated_degree}Degree Selection Strategy}

While the degree of $\Matrix{P}_{\sigma}^N(\Matrix{H})$ could be chosen freely, a more systematic strategy is necessary to account for the influence of system parameters, like the dimensions $m$, $n$ or the number of targeted eigenvalues $p$, on the wanted shape of the filter. This can be achieved, by utilizing the \gls{dos} $\rho(\sigma)$ of the matrix $\Matrix{H}$ at $\sigma$ and selecting the degree such that the number of eigenvalues, whose absolute value exceeds a prescribed threshold of $P^{N}_{\sigma}(\sigma)\exp{(-\frac{1}{2})}$, equals the number of requested eigenvalues $p$.~\cite{Sierant_2020} 

\begin{figure}[htbp]
    \centering
    \includegraphics{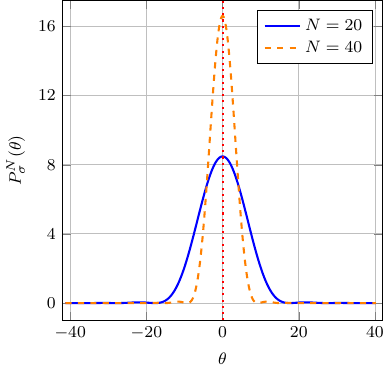}
    \caption{Influence of the degree on the width of the scalar-valued \Chebychev~polynomial approximation of the \Dirac-delta distribution centered at $\sigma = 0$ with jackson smoothing for $N = 20$ and $N = 40$.}\label{fig:degree}
\end{figure}

As the number of requested eigenvalues $p$ is small against the dimension of $\Matrix{H}$ one can assume that $\rho(\theta) \approx \rho(\sigma)$ for any eigenvalue $\theta$ in the interval $[\sigma-\delta, \sigma+\delta]$, with $P^{N}_{\sigma}(\sigma \pm \delta) \approx P^{N}_{\sigma}(\sigma) \exp{(-\frac{1}{2})}$, leading to 
\begin{align*}
    p = \int_{\sigma-\delta}^{\sigma+\delta} \rho(\theta)\,\text{d}\theta \approx 2 \delta \times \rho(\sigma).
\end{align*}
Using that the \Chebychev-expansion of the \Dirac-delta distribution with \Jackson~smoothing results in a broadened \Gaussian~peak of width $\delta \propto N^{-1}, {(\lambda_{\max} - \lambda_{\min})}^{-1}$ (see Figure~\ref{fig:degree})~\cite{Sierant_2020, Weisse_2006}, leads to  
\begin{equation}
    N \propto \frac{(\lambda_{\max} - \lambda_{\min})}{p} \rho(\sigma), \label{eq:automatic_degree}
\end{equation}
giving an explicit dependence of the degree $N$ on the number of requested eigenvalues $p$, the extremal eigenvalues $\lambda_{\min}, \lambda_{\max}$, and the \gls{dos} $\rho(\sigma)$ at $\sigma$. Here, $\rho(\sigma)$ can be computed for a sparse matrix $\Matrix{H}$ using iterative methods, and both $\lambda_{\min}, \lambda_{\max}$ and $\rho(\sigma)$ may depend on the dimensions $m$ and $n$.

\subsection{\label{subsec:termination}Termination Condition}

As for the unfiltered problem in Section~\ref{sec:riemannian_cg_method}, the \PRCG~terminates when the \Frobenius~norm of the \Riemannian~gradient of $f_{\Matrix{P}}$ at the next iterate $X_{k+1} \in \NManifold$ is smaller than some tolerance $\epsilon$ (see Algorithm~\ref{alg:riemannian_cg_method}), i.e if  
\begin{align}
    \FNorm{\RGradient f_{\Matrix{P}}(\Matrix{X}_{k+1})} < \epsilon.\label{eq:termination}   
\end{align}

However, numerical experiments show that $\FNorm{\RGradient f_{\Matrix{P}}(\Matrix{X}_{k+1})}$ increases with the degree $N$, making it necessary to modify the termination condition, to ensure that the \PRCG~does not terminate prematurely for large degrees. In the following, we do this by replacing Equation~\ref{eq:termination} by
\begin{equation}
    \frac{\FNorm{\RGradient f_{\Matrix{P}}(\Matrix{X}_{k+1})}}{\FNorm{\RGradient f_{\Matrix{P}}(\Matrix{Y})}}  < \epsilon, \label{eq:random_normalization}
\end{equation}
for some uniformly distributed $Y \in \NManifold$, as this could not only be observed to dampen the dependence of the termination condition on the degree, but also on the dimensions $m$, $n$, the number of requested eigenvalues $p$ and the rank $r$.  

%% file: sections/numerical_results.tex
\section{\label{sec:numerical_results}Numerical Experiments}

\subsection{\label{subsec:model}Benchmarking Model}

For the following numerical experiments, we consider the example of a one-dimensional disordered spin chain with \gls{mbl} \Hamiltonian:
\begin{equation}
    \Operator{H} = \sum_{i=1}^{L}{\left(\Operator{S}_i^x \Operator{S}^x_{i+1} + \Operator{S}_i^y \Operator{S}^y_{i+1} + \Operator{S}_i^z \Operator{S}^z_{i+1}\right)} + \sum_{i=1}^{L}{h_i \Operator{S}_i^z}, \label{eq:mlb_hamiltonian} 
\end{equation}
where $\vec{\Operator{S}}_i = {(\Operator{S}_i^x, \Operator{S}_i^y, \Operator{S}_i^z)}^\intercal$ are spin-$1/2$ operators, $L$ is the system size, $h_i \in [-W, W]$ with $i = 1, \ldots, L$ are independent, uniformly distributed random variables with disorder strength $W$, and periodic boundary conditions are assumed.

According to~\cite{Sierant_2020}, the \Hamiltonian~in Equation~\ref{eq:mlb_hamiltonian} can be written as a real symmetric sparse matrix $\Matrix{H} \in \Realnumbers^{\MLBDim \times \MLBDim}$ with dimension $\MLBDim = 2^L$ by considering a basis of eigenstates of the $\Operator{S}^z_i$-operators. We can reduce the dimension of $\Matrix{H}$ to 
\begin{equation*}
    \MLBDim = \binom{L}{L/2} \propto \frac{2^L}{\sqrt{L}},
\end{equation*}
by restricting to the zero-magnetization sector, i.e., the eigenspace of $\sum_i \Operator{S}_i^z$ with eigenvalue $0$.

\subsection{\label{subsec:scaling}Scaling of the Degree}

As described in Section~\ref{subsec:automated_degree}, the degree of $\Matrix{P}^{N}_{\sigma}(\Matrix{H})$ should be chosen in accordance with Equation~\ref{eq:automatic_degree} and, therefore, depends on the \gls{dos} $\rho(\sigma)$ of $\Matrix{H}$ at $\sigma$, the extremal eigenvalues $\lambda_{\min}$, $\lambda_{\max}$, and the number of eigenvalues $p$.

Based on some general bounds for the extremal eigenvalues of local \Hamiltonians~\cite{Harrow_2017}, and a na\"{\i}ve comparison with Equation~\ref{eq:mlb_hamiltonian}, we expect the extremal eigenvalues of an \gls{mbl} system to scale linearly with the system size $L$ and the disorder strength $W$ (at least for large $W$). Furthermore, for $\sigma = 0$ the \gls{dos} is a \Gaussian~\cite{Sierant_2020} and can be well approximated by 
\begin{equation*}
    \rho(0) = \frac{\MLBDim}{\Gamma} \propto \frac{2^L}{W L},
\end{equation*}
using $\Gamma \propto W \sqrt{L}$, which results in the following dependence for the degree:
\begin{equation}
    N \propto \frac{2^L}{p}.\label{eq:degree_mlb}
\end{equation}

\begin{figure}[htbp]
    \centering

    \begin{minipage}[t]{0.49\columnwidth}
        \centering
        \includegraphics{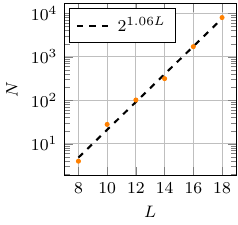}
    \end{minipage}%
    \hspace{1pt}%
    \begin{minipage}[t]{0.49\columnwidth}
        \centering
        \includegraphics{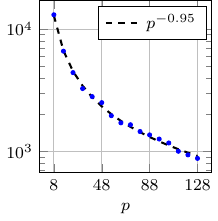}
    \end{minipage}%
    
    \vspace{0.5em}%

    \begin{minipage}[t]{0.49\columnwidth}
        \centering
        \includegraphics{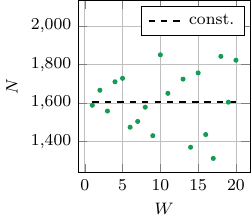}
    \end{minipage}
    
    \caption{Required degree $N$ as a function of the system size $L$, the number of requested eigenvalues $p$ and the disorder strength $W$, together with expected scaling from Equation~\ref{eq:degree_mlb}.~\textbf{Top left:} dependence on system size $L$ for fixed $p = 64$ and $W = 15$.~\textbf{Top right:} dependence on number of eigenvalues $p$ for fixed $L = 16$ and $W = 15$.~\textbf{Bottom:} dependence on disorder strength $W$ for fixed $L = 16$ and $p = 64$. Solid symbols show the computed degrees, while dashed 
lines represent the corresponding fits.}\label{fig:automated_degree}
\end{figure}

To assess whether this theoretically predicted dependence holds, we compute the $p$ target eigenvalues $\lambda_1, \ldots, \lambda_p$ using a shift-and-invert method implemented in the \texttt{Arpack.jl} package~\cite{Arpack_2024} and explicitly determine the minimal degree $N$ such that
\begin{equation*}
    P^{N}_{0}(\lambda_1), \ldots, P^{N}_{0}(\lambda_p) \geq P^{N}_{0}(0)\exp{\left(-\frac{1}{2}\right)},
\end{equation*}
holds exclusively for the target eigenvalues, and not for any others. We then analyze how this degree scales with the system parameters, i.e the system size $L$, the number of requested eigenvalues $p$, and the disorder strength $W$. The results are presented in Figure~\ref{fig:automated_degree}, together with fits corresponding to the scaling laws predicted by Equation~\ref{eq:degree_mlb}.

In the top-left panel, the computed degree $N$ is plotted as a function of the system size $L$ for fixed $p = 64$ and $W = 15$, exhibiting approximately exponential growth ($\propto 2^{1.06 L}$). The top-right panel shows an inverse dependence ($\propto p^{-0.95}$) on the number of eigenvalues $p$ for fixed $L = 16$ and $W = 15$. In contrast, the bottom panel reveals no discernible dependence on the disorder strength $W$ for fixed $L = 16$ and $p = 64$.

The data for $L$ and $p$ are in good agreement with the theoretical predictions of Equation~\ref{eq:degree_mlb}. For $W$, the data fluctuate by at most $\sim 20\%$ around an approximately constant value, consistent with the absence of any predicted dependence.

\subsection{\label{subsec:normalization}Normalization of the Termination Condition}

As discussed in Section~\ref{subsec:termination}, the magnitude of the \Riemannian~gradient depends strongly on the polynomial degree $N$ as well as on the system size $L$, the number of requested eigenvalues $p$ and the disorder strength $W$, rendering the standard unnormalized termination criterion of the \PRCG~(see Equation~\ref{eq:termination}) unreliable.

\begin{figure}[htbp]
    \centering
    
    \begin{minipage}[t]{0.49\columnwidth}
        \centering
        \adjustbox{valign=t}{\includegraphics{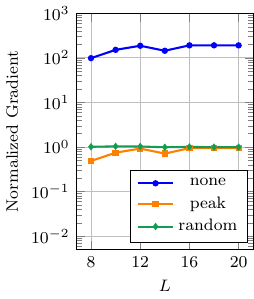}}
    \end{minipage}
    \hspace{-10pt}
    \begin{minipage}[t]{0.49\columnwidth}
        \centering
        \adjustbox{valign=t}{\includegraphics{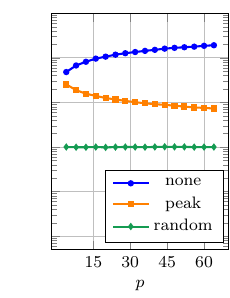}}
    \end{minipage}
    
    \vspace{0.5em}
    
    \begin{minipage}[t]{0.49\columnwidth}
        \centering
        \adjustbox{valign=t}{\includegraphics{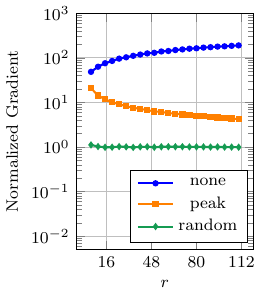}}
    \end{minipage}
    \hspace{-10pt}
    \begin{minipage}[t]{0.49\columnwidth}
        \centering
        \adjustbox{valign=t}{\includegraphics{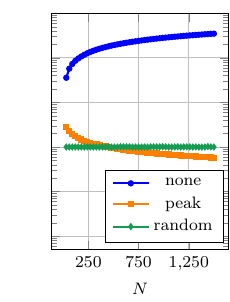}}
    \end{minipage}
    
    \caption{Scaling of the normalized gradient norm for different choices of normalization: no normalization (\texttt{none}), normalization by the peak value of the filter (\texttt{peak}), and randomized normalization as defined in Equation~\ref{eq:random_normalization} (\texttt{random}).~\textbf{Top left:} dependence on system size $L$ for fixed $p = 64$, $W = 15$, $r = 110$, and $N = 500$.~\textbf{Top right:} dependence on the number of eigenvalues $p$ for fixed $L = 16$, $W = 15$, $r = 110$, and $N = 500$.~\textbf{Bottom left:} dependence on the rank $r$ for fixed $L = 16$, $W = 15$, $p = 64$, and $N = 500$.~\textbf{Bottom right:} dependence on the polynomial degree $N$ for fixed $L = 16$, $p = 64$, $W = 15$, and $r = 110$. The plots in each row share the same y-axis scale.}\label{fig:normalization}
\end{figure}

To validate the proposed randomized normalization in Equation~\ref{eq:random_normalization}, based on the \Frobenius~norm of the \Riemannian~gradient at a random point $Y \in \NManifold$, we compare its scaling with respect to the polynomial degree $N$, the system size $L$, the number of eigenvalues $p$, and the rank $r$ against both the unnormalized case and a normalization based on the value $P_\sigma^N(\sigma)$ of the filter at $\sigma$, commonly employed in subspace methods~\cite{Sierant_2020}. The results are shown in Figure~\ref{fig:normalization}, for $\sigma = 0$. 

For the dependence on the system size $L$ (top-left panel, fixed number of eigenvalues $p = 64$, disorder strength $W = 15$, rank $r = 110$, polynomial degree $N = 500$), all normalization strategies exhibit only a weak variation. However, the proposed normalization, as well as the peak normalization, yield values consistently of order one, indicating an effective removal of residual 
scaling effects. 

A clearer distinction emerges for the dependence on the number of eigenvalues $p$ (top-right panel, fixed system size $L = 16$, disorder strength $W = 15$, rank $r = 110$, polynomial degree $N = 500$). While the unnormalized gradient norm increases with $p$ and the use of the peak-based normalization leads to a decrease of the normalized gradient norm, both exhibit large variations in magnitude. In contrast, the randomized normalization results in an approximately constant value close to unity.

A similar behavior is observed for the dependence on the rank $r$ (bottom-left panel, fixed system size $L = 16$, disorder strength $W = 15$, number of eigenvalues $p = 64$, polynomial degree $N = 500$), where both the unnormalized and peak-normalized quantities show significant variation, whereas the randomized normalization again leads to a nearly constant behavior.

Finally, for increasing polynomial degree $N$ (bottom-right panel, fixed system size $L = 16$, disorder strength $W = 15$, number of eigenvalues $p = 64$, rank $r = 110$), the unnormalized gradient norm grows strongly for smaller degrees and starts to plateau for larger $N$, while the peak-based normalization only partially compensates for this effect, leading to an overall decrease with degree. In contrast, the randomized normalization effectively removes the dependence on $N$, yielding values that remain approximately constant.

Overall, normalization based on the \Frobenius~norm of the \Riemannian~gradient at a random point provides the most stable scaling across all parameters, supporting its use within the termination criterion.

\subsection{\label{subsec:full_rank}Properties of the PRCG Method for Full Rank}

We next investigate the convergence behavior of the \PRCG~in the full-rank setting, i.e., without the low-rank constraint in Problem~\ref{prob:constraint_trace_problem}, focusing on its dependence on the polynomial degree $N$ and the termination tolerance $\epsilon$. This controlled setting allows us to assess the properties of the polynomial filtering ansatz and to demonstrate that it reliably computes interior eigenvalues, while avoiding the additional complexities of the low-rank regime, which will be discussed in Sections~\ref{subsec:low_rank} to~\ref{subsec:convergence}.

The main quantity used to assess convergence in the full-rank setting is the mean relative error between the approximate eigenvalues $\tilde{\lambda}_1, \ldots, \tilde{\lambda}_p$ and the corresponding exact eigenvalues $\lambda_1, \ldots, \lambda_p$ closest to $\sigma = 0$, defined as
\begin{equation*}
    \epsilon_{\text{rel}} = \frac{1}{p} \sum_{i=1}^{p} 
    \frac{|\tilde{\lambda}_i - \lambda_i|}{|\lambda_i|},
\end{equation*}
where we assume $\lambda_i \neq 0$ for all $i = 1, \ldots, p$. The reference eigenvalues were obtained using the shift-and-invert method from the \texttt{Arpack.jl} package~\cite{Arpack_2024}, while the approximate eigenvalues $\tilde{\lambda}_1, \ldots, \tilde{\lambda}_p$ were computed using a custom implementation of the \PRCG~in \texttt{Julia}~\cite{Julia_2017}.

\begin{figure}[htbp]
    \centering
    
    \begin{minipage}[t]{0.49\columnwidth}
        \centering
        \adjustbox{valign=t}{\includegraphics{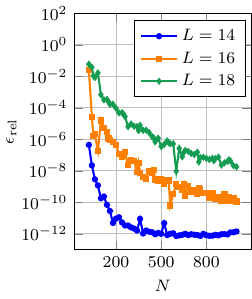}}
    \end{minipage}%
    \hspace{2pt}%
    \begin{minipage}[t]{0.49\columnwidth}
        \centering
        \adjustbox{valign=t}{\includegraphics{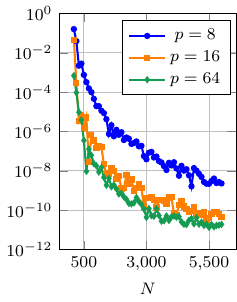}}
    \end{minipage}%

    \vspace{0.5em}%
    
    \begin{minipage}[t]{0.49\columnwidth}
        \centering
        \includegraphics{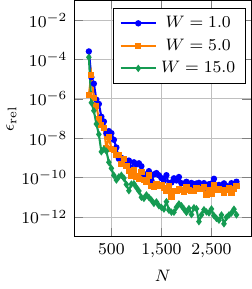}
    \end{minipage}%
    \hspace{2pt}%
    \begin{minipage}[t]{0.49\columnwidth}
        \centering
        \includegraphics{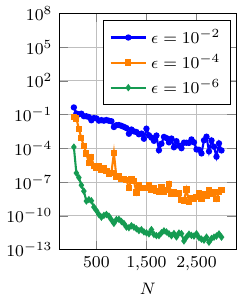}
    \end{minipage}%
    
    \caption{Mean relative error $\epsilon_{\text{rel}}$ of the computed eigenvalues for the full-rank case as a function of the polynomial degree $N$.~\textbf{Top left:} dependence on the system size $L = 14, 16, 18$ for fixed $p = 64$, $W = 5$, $\epsilon = 10^{-6}$.~\textbf{Top right:} dependence on the number of eigenvalues $p = 8, 16, 64$ for fixed $L = 18$, $W = 5$, $\epsilon = 10^{-6}$.~\textbf{Bottom left:} dependence on the disorder strength $W = 1, 5, 15$ for fixed $L = 16$, $p = 64$, $\epsilon = 10^{-6}$.~\textbf{Bottom right:} dependence on the termination tolerance $\epsilon= 10^{-2}, 10^{-4}, 10^{-6}$ for fixed $L = 16$, $p = 64$, $W = 15$.}\label{fig:degree_full}
\end{figure}

Figure~\ref{fig:degree_full} depicts the mean relative error $\epsilon_{\text{rel}}$ of the computed eigenvalues, using a random initialization, as a function of the polynomial degree $N$, highlighting the dependence on system size $L$, number of eigenvalues $p$, disorder strength $W$, and termination tolerance $\epsilon$.

In the top-left panel, the dependence on system size $L$ is shown for fixed $p = 64$, $W = 5$, and $\epsilon = 10^{-6}$: smaller systems reach high precision at lower polynomial degrees, while larger systems require higher degrees. The top-right panel depicts the effect of an increasing number of target eigenvalues $p$ for fixed $L = 18$, $W = 15$, and $\epsilon = 10^{-6}$: the larger the number of requested eigenvalues $p$, the smaller the necessary degree $N$. The bottom-left panel shows the impact of disorder strength $W$ for fixed $L = 16$, $p = 64$, and $\epsilon = 10^{-6}$: higher $W$ leads to higher precision for lower degrees. Finally, the bottom-right panel illustrates the effect of the termination tolerance $\epsilon$ for fixed $L = 16$, $p = 64$, and $W = 15$: tighter tolerances increase precision for the same degree, as this enforces a more stringent convergence criterion. It was observed in all four experiments that excessively large polynomial degrees can deteriorate the results, as the filter becomes too narrow to capture all $p$ target eigenvalues.

The observed trends for $L$ and $p$ closely follow the theoretical expectations from Section~\ref{subsec:automated_degree}, whereas the precision shows a dependence on $W$, which was not predicted. This effect is reasonable, as the disorder strength $W$ influences the spectral density around $\sigma = 0$, affecting how easily the targeted eigenvalues can be separated from unwanted ones.

\begin{figure}[htbp]
    \centering

    \begin{minipage}[t]{0.49\columnwidth}
        \centering
        \includegraphics{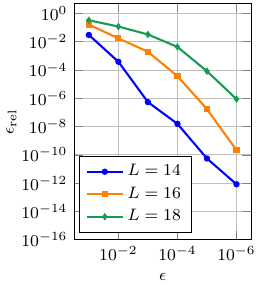}
    \end{minipage}%
    \hspace{0pt}%
    \begin{minipage}[t]{0.49\columnwidth}
        \centering
        \includegraphics{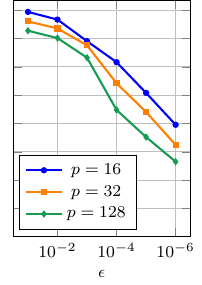}
    \end{minipage}%
    
    \vspace{-5pt}%
    
    \begin{minipage}[t]{0.49\columnwidth}
        \centering
        \includegraphics{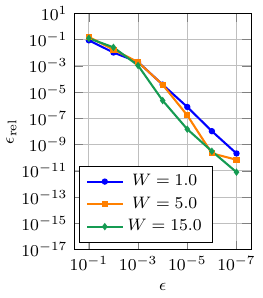}
    \end{minipage}%
    \hspace{0pt}%
    \begin{minipage}[t]{0.49\columnwidth}
        \centering
        \includegraphics{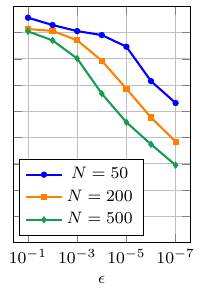}
    \end{minipage}%

    \caption{Mean relative error $\epsilon_{\text{rel}}$ of the computed eigenvalues for the full-rank case as a function of the termination tolerance $\epsilon$.~\textbf{Top left:} dependence on the system size $L = 14, 16, 18$ for fixed $p = 64$, $W = 5$, $N = 500$.~\textbf{Top right:} dependence on the number of eigenvalues $p = 16, 32, 128$ for fixed $L = 18$, $W = 5$, $N = 1500$.~\textbf{Bottom left:} dependence on the disorder strength $W = 1, 5, 15$ for fixed $L = 16$, $p = 64$, $N = 500$.~\textbf{Bottom right:} dependence on the polynomial degree $N = 50, 200, 500$ for fixed $L = 16$, $p = 64$, $W = 15$. The plots in each row share the same y-axis scale.}\label{fig:tolerance_full}
\end{figure}

Next, we consider the dependence of the mean relative error $\epsilon_{\text{rel}}$ of the computed eigenvalues, using a random initialization, on the termination tolerance $\epsilon$ in Figure~\ref{fig:tolerance_full}, highlighting the impact of the system size $L$, the number of targeted eigenvalues $p$, the disorder strength $W$, and the polynomial degree $N$.

In the top-left panel, the dependence on system size $L$ is shown for fixed $p = 64$, $W = 5$, and $N = 500$: tighter termination tolerances lead to improved precision, with smaller systems achieving higher accuracy overall. The top-right panel depicts the effect of an increasing number of target eigenvalues $p$ for fixed $L = 18$, $W = 5$, and $N = 1500$: increasing $p$ improves accuracy, while tighter tolerances consistently enhance precision. The bottom-left panel shows the impact of disorder strength $W$ for fixed $L = 16$, $p = 64$, and $N = 500$: higher $W$ leads to improved accuracy, and tighter tolerances further refine the results. Finally, the bottom-right panel illustrates the effect of the polynomial degree $N$ for fixed $L = 16$, $p = 64$, and $W = 15$: larger $N$ improves accuracy, while decreasing $\epsilon$ systematically increases precision. 

Across all settings, tighter termination tolerances improve the results, and for fixed $\epsilon$, the trends remain consistent with previous observations: accuracy increases for smaller $L$, larger $p$, larger $W$, and higher $N$.

Overall, both experiments demonstrate that the \PRCG~can be used to reliably compute interior eigenvalues in the full-rank setting. While the accuracy depends on the system parameters, it is primarily governed by the choice of the polynomial degree $N$ and the termination tolerance $\epsilon$, with higher degrees and tighter tolerances generally leading to improved precision.

\subsection{\label{subsec:low_rank}Properties of the PRCG Method for Low Rank}

We extend our investigation from the full-rank to the low-rank setting to examine its impact on the convergence of the \PRCG~relative to the truncated eigenspace method. In particular, we analyze convergence as a function of the rank $r$, and explore the influence of key system parameters, including the system size $L$, the number of targeted eigenvalues $p$, and the disorder strength $W$.

In the low-rank regime, a new challenge arises: it is not immediately clear which approximate eigenvalue, computed either by the \PRCG~or the truncated eigenspace method, corresponds to which exact eigenvalue, making a direct element-wise comparison ambiguous. To address this, we construct a cost matrix in which each entry represents the relative error between a computed eigenvalue and an exact eigenvalue closest to $\sigma = 0$. Specifically, for $p$ computed eigenvalues $\tilde{\lambda}_1, \ldots, \tilde{\lambda}_p$ and exact eigenvalues $\lambda_1, \ldots, \lambda_p$, we define
\begin{equation*}
    \Matrix{C}_{ij} = \frac{|\tilde{\lambda}_i - \lambda_j|}{|\lambda_j|}, \quad i,j = 1,\dots, p.
\end{equation*}
We then apply the \Hungarian~algorithm~\cite{Kuhn_1955} to this matrix to find the assignment that minimizes the trace of $\Matrix{C}$, i.e., the sum of the selected relative errors.

This procedure yields an optimal ordering of the computed eigenvalues with respect to the exact ones, allowing us to evaluate the mean relative error consistently:
\begin{equation*}
    \epsilon_{\text{rel}}^{\text{opt}} = \frac{1}{p} \sum_{i=1}^{p} \Matrix{C}_{i, \pi(i)},
\end{equation*}
where $\pi(i)$ denotes the index assigned to $\tilde{\lambda}_i$ by the \Hungarian~algorithm. 

As previously mentioned, the reference eigenvalues were computed using the shift-and-invert method implemented in the \texttt{Arpack.jl} package~\cite{Arpack_2024}. The approximate eigenvalues were obtained either via a truncated eigenspace method --- realized through a low-rank column decomposition of the full-rank solution using a truncated \gls{svd} --- or via a custom \texttt{Julia}-implementation~\cite{Julia_2017} of the \PRCG.

\begin{figure}[htbp]
    \centering

    \begin{minipage}[t]{0.49\columnwidth}
        \centering
        \adjustbox{valign=t}{\includegraphics{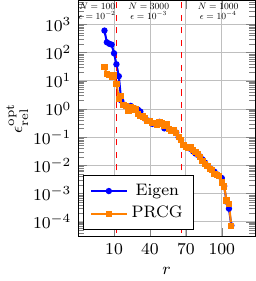}}
    \end{minipage}
    \hfill 
    \begin{minipage}[t]{0.49\columnwidth}
        \centering
        \adjustbox{valign=t}{\includegraphics{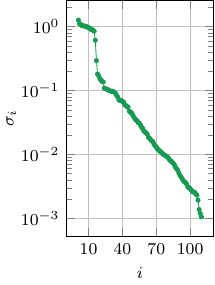}}
    \end{minipage}
    \caption{\textbf{Left:} mean relative eigenvalue error $\epsilon_{\text{rel}}^{\text{opt}}$ as a function of the rank $r$ for the truncated eigenspace method (\texttt{Eigen}) and the \PRCG~(\texttt{PRCG}), using \emph{random initialization} for fixed system size $L=16$, number of eigenvalues $p=16$ and disorder strength $W=15$. Vertical lines indicate changes in the polynomial degree $N$ and the termination tolerance $\epsilon$: ($N = 100, \epsilon = 10^{-2}$), ($N = 3000, \epsilon = 10^{-3}$) and ($N = 1000, \epsilon = 10^{-4}$).~\textbf{Right:} singular values $\sigma_i$ of the reshaped full-rank reference solution, shown as a function of the index $i$.}\label{fig:rank_theory}
\end{figure}

The left panel of Figure~\ref{fig:rank_theory} shows the mean relative eigenvalue error $\epsilon_{\text{rel}}^{\text{opt}}$ as a function of the rank $r$ for the \PRCG~(using random initialization) and the truncated eigenspace method, for fixed system size $L = 16$, number of requested eigenvalues $p = 16$, and disorder strength $W = 15$. The polynomial degree $N$ and the termination tolerance $\epsilon$ used in the \PRCG~were adjusted across the rank range: from $N = 100$ and $\epsilon = 10^{-2}$ for small ranks, over $N = 3000$ and $\epsilon = 10^{-3}$ for intermediate ranks, and to $N = 1000$ and $\epsilon = 10^{-4}$ for large ranks.

Two distinct regimes emerge: for small ranks, the \PRCG~clearly outperforms the truncated eigenspace method; however, in the intermediate- and large-rank regime, this advantage rapidly diminishes, and both methods achieve nearly identical accuracy. Notably, the polynomial degree $N$ strongly influences the convergence of the \PRCG~across the full range of ranks. For small ranks, a relatively low degree $N = 100$ suffices, while larger degrees can actually degrade performance. The highest degree is required in the intermediate-rank regime, whereas a moderate degree $N = 1000$ suffices for larger ranks (except in the full-rank limit, where a higher degree is again necessary). The termination tolerance $\epsilon$ has a smaller impact on convergence compared to $N$, but its influence grows for larger ranks, necessitating a stricter value of $\epsilon = 10^{-4}$.

The transition between the regimes can be explained by the singular value structure of the reshaped full-rank reference solution, shown in the right panel of Figure~\ref{fig:rank_theory}. The singular values exhibit a pronounced decay of approximately one order of magnitude between the low- and intermediate-rank regimes. The index at which this decay occurs coincides with the rank at which the advantage of \PRCG~begins to vanish, strongly suggesting a correlation between the change in singular value structure and the performance benefits of the method.

\begin{figure}[htbp]
    \centering

    \begin{minipage}[t]{0.49\columnwidth}
        \centering
        \adjustbox{valign=t}{\includegraphics{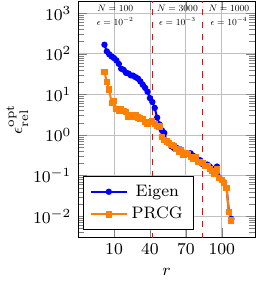}}
    \end{minipage}\hfill
    \begin{minipage}[t]{0.49\columnwidth}
        \centering
        \adjustbox{valign=t}{\includegraphics{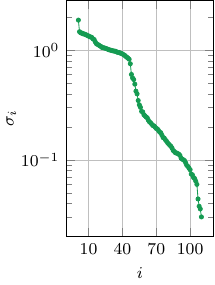}}
    \end{minipage}
    \caption{\textbf{Left:} mean relative eigenvalue error $\epsilon_{\text{rel}}^{\text{opt}}$ as a function of the rank $r$ for the truncated eigenspace method (\texttt{Eigen}) and the \PRCG~(\texttt{PRCG}), using \emph{random initialization} for fixed system size $L=16$, number of eigenvalues $p=64$ and disorder strength $W=15$. Vertical lines indicate changes in the polynomial degree $N$ and the termination tolerance $\epsilon$: ($N = 100, \epsilon = 10^{-2}$), ($N = 3000, \epsilon = 10^{-3}$) and ($N = 1000, \epsilon = 10^{-4}$).~\textbf{Right:} singular values $\sigma_i$ of the reshaped full-rank reference solution, shown as a function of the index $i$.}\label{fig:rank_theory_M}
\end{figure}

In the left panel of Figure~\ref{fig:rank_theory_M}, we study the dependence of the convergence of both methods on the number of targeted eigenvalues $p$, using the same system parameters as before ($L = 16$ and $W = 15$), but for a larger number of eigenvalues, $p = 64$. The \PRCG~was again randomly initialized, and the polynomial degree $N$ and termination tolerance $\epsilon$ were adjusted across the rank range: from $N = 100$ and $\epsilon = 10^{-2}$ for small ranks, over $N = 3000$ and $\epsilon = 10^{-3}$ for intermediate ranks, and to $N = 1000$ and $\epsilon = 10^{-4}$ for large ranks.

As in the $p = 16$ case, the \PRCG~outperforms the truncated eigenspace method in the low-rank regime, while yielding similar relative errors for larger ranks. However, its advantage now persists to higher ranks before collapsing. Another notable difference compared to Figure~\ref{fig:rank_theory} is that the overall mean relative errors for both methods are larger, indicating that the shared low-rank assumption becomes harder to satisfy as the number of target eigenvalues increases. The polynomial degrees and termination tolerances required to achieve convergence were the same as before.

The convergence trends can again be explained by the singular value distribution of the reshaped full-rank reference solution, shown in the right panel of Figure~\ref{fig:rank_theory_M}, as the singular values now begin to decay at a higher index than for $p = 16$, corresponding to the rank at which the \PRCG~eventually loses its advantage.

\begin{figure}[htbp]
    \centering

    \begin{minipage}[t]{0.49\columnwidth}
        \centering
        \adjustbox{valign=t}{\includegraphics{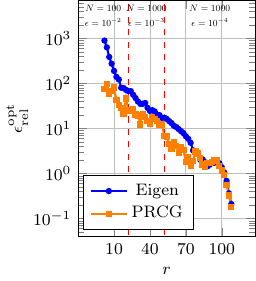}}
    \end{minipage}\hfill
    \begin{minipage}[t]{0.49\columnwidth}
        \centering
        \adjustbox{valign=t}{\includegraphics{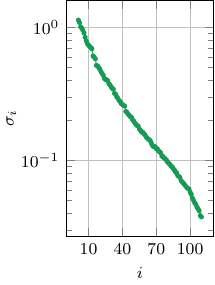}}
    \end{minipage}
    \caption{\textbf{Left:} mean relative eigenvalue error $\epsilon_{\text{rel}}^{\text{opt}}$ as a function of the rank $r$ for the truncated eigenspace method (\texttt{Eigen}) and the \PRCG~(\texttt{PRCG}), using \emph{random initialization} for fixed system size $L=16$, number of eigenvalues $p=16$ and disorder strength $W=5$. Vertical lines indicate changes in the polynomial degree $N$ and the termination tolerance $\epsilon$: ($N = 100, \epsilon = 10^{-2}$), ($N = 1000, \epsilon = 10^{-3}$) and ($N = 1000, \epsilon = 10^{-4}$).~\textbf{Right:} singular values $\sigma_i$ of the reshaped full-rank reference solution, shown as a function of the index $i$.}\label{fig:rank_theory_W}
\end{figure}

The influence of the disorder strength $W$ on the convergence is considered in the left panel of Figure~\ref{fig:rank_theory_W}, which shows the mean relative eigenvalue error $\epsilon_{\text{rel}}^{\text{opt}}$ as a function of the rank $r$ for the \PRCG~(using random initialization) and the truncated eigenspace method, for system size $L = 16$, number of target eigenvalues $p = 16$, and a smaller disorder strength $W = 5$. As before, the polynomial degree $N$ and termination tolerance $\epsilon$ were adjusted across the rank range: from $N = 100$ and $\epsilon = 10^{-2}$ for small ranks, over $N = 1000$ and $\epsilon = 10^{-3}$ for intermediate ranks, and to $N = 1000$ and $\epsilon = 10^{-4}$ for large ranks.

Compared to the $W = 15$ case, the general structure of the error curves is similar, but two notable differences are apparent. First, the advantage of the \PRCG~persists over a larger range of ranks before collapsing, reminiscent of the behavior seen for $p = 64$. Second, the mean relative errors in all regimes are higher, indicating that the shared low-rank approximation is more challenging to satisfy at smaller disorder strengths. These observations are consistent with the singular value distribution of the full-rank reference solution, shown in the right panel of Figure~\ref{fig:rank_theory_W}, where the decay of singular values occurs more slowly and gradually than for larger $W$.

The termination tolerances used were the same as in the previous two cases. However, unlike before, the polynomial degree required for intermediate ranks was the same as for large ranks ($N = 1000$), with higher degrees actually deteriorating the convergence results.

\begin{figure}[htbp]
    \centering

    \begin{minipage}[t]{0.49\columnwidth}
        \centering
        \adjustbox{valign=t}{\includegraphics{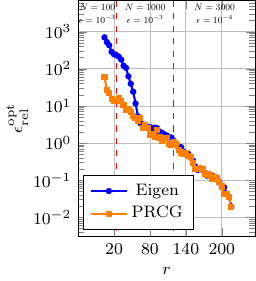}}
    \end{minipage}\hfill
    \begin{minipage}[t]{0.49\columnwidth}
        \centering
        \adjustbox{valign=t}{\includegraphics{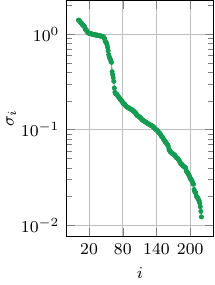}}
    \end{minipage}
    \caption{\textbf{Left:} mean relative eigenvalue error $\epsilon_{\text{rel}}^{\text{opt}}$ as a function of the rank $r$ for the truncated eigenspace method (\texttt{Eigen}) and the \PRCG~(\texttt{PRCG}), using \emph{random initialization} for fixed system size $L=18$, number of eigenvalues $p=64$ and disorder strength $W=15$. Vertical lines indicate changes in the polynomial degree $N$ and the termination tolerance $\epsilon$: ($N = 100, \epsilon = 10^{-2}$), ($N = 1000, \epsilon = 10^{-3}$) and ($N = 3000, \epsilon = 10^{-4}$).~\textbf{Right:} singular values $\sigma_i$ of the reshaped full-rank reference solution, shown as a function of the index $i$.}\label{fig:rank_theory_L}
\end{figure}

Lastly, the influence of the system size $L$ on the convergence can be assessed by comparing the results from the left panel of Figure~\ref{fig:rank_theory_M} with those shown in the left panel of Figure~\ref{fig:rank_theory_L}. The latter displays the mean relative eigenvalue error $\epsilon_{\text{rel}}^{\text{opt}}$ as a function of the rank $r$ for the \PRCG\ (using random initialization) and the truncated eigenspace method, for a larger system size $L = 18$, while keeping the number of target eigenvalues fixed at $p = 64$ and the disorder strength at $W = 15$.

As before, the polynomial degree $N$ and termination tolerance $\epsilon$ were adjusted across the rank range: starting from $N = 100$ and $\epsilon = 10^{-2}$ for small ranks, increasing to $N = 1000$ and $\epsilon = 10^{-3}$ for intermediate ranks, and reaching $N = 3000$ and $\epsilon = 10^{-4}$ for large ranks.

When comparing the results to the $L = 16$ case, the overall structure remains very similar. However, the advantage of the \PRCG\ persists over a larger range of ranks before collapsing, while still occupying a comparable fraction of the total rank range as in the $L = 16$ case. Moreover, the large-range regime now necessitates the use of larger degrees $N = 3000$, while $N = 1000$ is sufficient for intermediate ranks. As in the previous examples, these observations are consistent with the singular value distribution of the full-rank reference solution, shown in the right panel of Figure~\ref{fig:rank_theory_L}.

It should be noted that all previous experiments employed random initialization of the \PRCG. As discussed in Section~\ref{subsec:defining_method}, an alternative is provided by the randomized subspace initialization. Empirically, we observe that for low ranks, random initialization yields slightly fewer iterations of the \PRCG, whereas for intermediate and high ranks --- particularly in the full-rank regime --- the randomized subspace initialization can substantially reduce the number of iterations required, thereby improving convergence efficiency without compromising accuracy.

\subsection{\label{subsec:informed_initialization}Informed Initialization}

\begin{figure}[htbp]
    \centering

    \begin{minipage}[t]{0.49\columnwidth}
        \centering
        \includegraphics{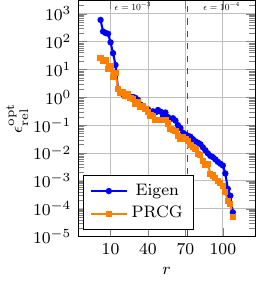}
    \end{minipage}\hfill
    \begin{minipage}[t]{0.49\columnwidth}
        \centering
        \includegraphics{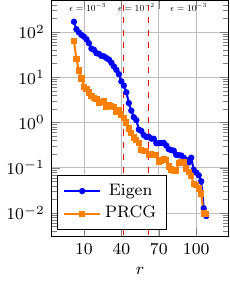}
    \end{minipage}
    
    \vspace{0.5em}

    \begin{minipage}[t]{0.49\columnwidth}
        \centering
        \includegraphics{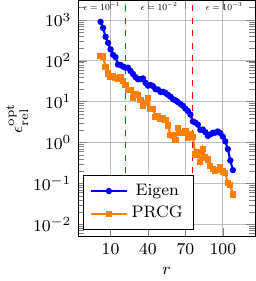}
    \end{minipage}\hfill
    \begin{minipage}[t]{0.48\columnwidth}
        \centering
        \includegraphics{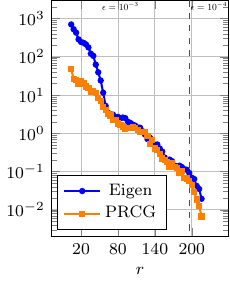}
    \end{minipage}
    
    \caption{Mean relative eigenvalue error $\epsilon_{\text{rel}}^{\text{opt}}$ as a function of the rank $r$ for the truncated eigenspace method (\texttt{Eigen}) and the \PRCG~(\texttt{PRCG}), using \emph{informed initialization}. Results are shown for different system parameters, namely the system size $L$, the number of eigenvalues $p$, and the disorder strength $W$, while the polynomial degree is fixed to $N = 10$. Vertical lines indicate changes in the termination tolerance $\epsilon$.~\textbf{Top left:} $L = 16$, $p = 16$, $W = 15$, with $\epsilon = 10^{-3}, 10^{-4}$.~\textbf{Top right:} $L = 16$, $p = 64$, $W = 15$, with $\epsilon = 10^{-3}, 10^{-2}, 10^{-3}$.~\textbf{Bottom left:} $L = 16$, $p = 16$, $W = 5$, with $\epsilon = 10^{-1}, 10^{-2}, 10^{-3}$.~\textbf{Bottom right:} $L = 18$, $p = 64$, $W = 15$, with $\epsilon = 10^{-3}, 10^{-4}$.}\label{fig:rank_eigenspace}
\end{figure}

We now consider the performance of the \PRCG~under an informed initialization, where it is initialized using the truncated eigenspace solution and subsequently employed only as an optimization step rather than as a full solver. In Figure~\ref{fig:rank_eigenspace} the mean relative eigenvalue error $\epsilon_{\text{rel}}^{\text{opt}}$ of the truncated eigenspace method and the \PRCG~(using informed initialization) is shown as a function of the rank $r$, again for $\sigma = 0$.

The top-left panel shows the results for system size $L = 16$, number of eigenvalues $p = 16$ and disorder strength $W = 15$, using a polynomial degree $N = 10$ and two termination tolerances, $\epsilon = 10^{-3}$ and $10^{-4}$. We observe that the \PRCG~consistently improves upon the eigenspace solution across almost all ranks. The improvement is most pronounced for small ranks, where the eigenspace approximation is relatively crude. For intermediate ranks, both methods achieve similar accuracy, while for larger ranks they again begin to diverge, with the \PRCG~yielding better results up to, but not including, the full-rank case. 

For a larger number of eigenvalues $p = 64$, with system size $L = 16$, disorder strength $W = 15$, polynomial degree $N = 10$, and termination tolerances $\epsilon = 10^{-3}, 10^{-2}, 10^{-3}$ (top-right panel), a similar behavior is observed, however, the improvement provided by the \PRCG~is more consistent across all ranks. In particular, the \PRCG~outperforms the eigenspace method for both small and large ranks, with the largest gains again occurring in the low-rank regime. 

For smaller disorder $W = 5$, with system size $L = 16$, number of eigenvalues $p = 64$, polynomial degree $N = 10$, and termination tolerances $\epsilon = 10^{-1}, 10^{-2}, 10^{-3}$ (bottom left panel), the improvement achieved by the \PRCG~is significant and relatively uniform across all ranks, even growing with rank, indicating that the optimization step is particularly beneficial. 

Lastly, for a larger system size $L = 18$, with number of eigenvalues $p = 64$, disorder strength $W = 15$, polynomial degree $N = 10$, and termination tolerances $\epsilon = 10^{-3}, 10^{-4}$ (bottom-right panel), the \PRCG~again consistently improves upon the eigenspace solution across all ranks, with the largest gains occurring in the low-rank regime, while for intermediate and large ranks the improvement is more modest, appearing to be smaller than in the $L = 16$ case.

A notable aspect of all scenarios is that only a very small polynomial degree ($N = 10$) is used. Despite this, the \PRCG~is able to substantially improve upon the eigenspace solution, indicating that the truncated eigenspace method already provides a coarse localization of the relevant spectral region. This, in turn, reduces the importance of polynomial filtering and highlights the effectiveness of the subsequent optimization step, particularly since the dominant computational cost of the method arises from evaluating the modified cost function in Equation~\ref{eq:pcost} at large polynomial degrees. Such consistent improvements across all ranks even for large polynomial degrees and small termination tolerances are not observed for either random initialization or initialization based on the randomized subspace method.

\subsection{\label{subsec:subspace}Subspace Approximation}

In addition to comparing the relative energy errors of the \PRCG~and truncated eigenspace methods, we also investigate how accurately both approaches approximate the underlying eigenspace itself. To this end, we measure the distance between the computed subspaces and the true eigenspace as a function of the rank.

It is well known that the distance between two subspaces $V$ and $W$ of equal dimension can be measured by the \Frobenius~norm of the difference of their corresponding orthogonal projectors, $\mathcal P_V$ and $\mathcal P_W$. Let $V = \Span(X)$, where $X \in \RealnumbersMNandP$ contains the $p$ reference eigenvectors, and let $W = \Span(\widetilde{X})$, where $\widetilde{X} \in \RealnumbersMNandP$ contains the $p$ eigenvectors computed by either method. The distance between the two subspaces is then given by
\begin{align*}
    \Dist_{X, \widetilde{X}} &= \FNorm{XX^\intercal - \widetilde{X}\widetilde{X}^\intercal} \\
    &= \sqrt{2p - 2\FNorm{X^\intercal \widetilde{X}}^2},
\end{align*}
where we used that the orthogonal projectors onto $\Span(X)$ and $\Span(\widetilde{X})$ are
\begin{equation*}
    \mathcal P_{\Span(X)} = XX^\intercal
    \qquad\text{and}\qquad
    \mathcal P_{\Span(\widetilde{X})}
    = \widetilde{X}\widetilde{X}^\intercal,
\end{equation*}
respectively, since both $X$ and $\widetilde{X}$ are orthonormal matrices.~\cite{Krumnow_2021}

As before, the reference eigenvectors forming $X$ were computed using the shift-and-invert method provided by the \texttt{Arpack.jl} package~\cite{Arpack_2024}. The approximate eigenvectors forming $\widetilde{X}$ were obtained either from the truncated eigenspace approach --- realized through a low-rank column decomposition of the full-rank solution via a truncated \gls{svd} --- or from a custom \texttt{Julia} implementation~\cite{Julia_2017} of the \PRCG.

\begin{figure}[htbp]
    \centering
    
    \begin{minipage}[t]{0.49\columnwidth}
        \centering
        \includegraphics{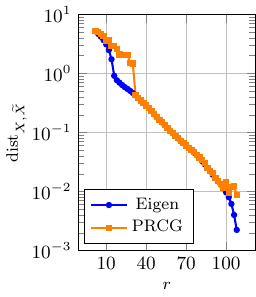}
    \end{minipage}%
    \hspace{0pt}%
    \begin{minipage}[t]{0.49\columnwidth}
        \centering
        \includegraphics{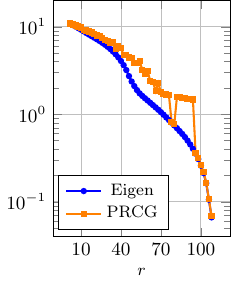}
    \end{minipage}%
    
    \vspace{-5pt}%
    
    \begin{minipage}[t]{0.49\columnwidth}
        \centering
        \includegraphics{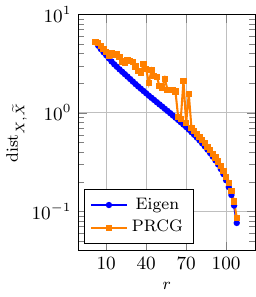}
    \end{minipage}%
    \hspace{0pt}%
    \begin{minipage}[t]{0.49\columnwidth}
        \centering
        \includegraphics{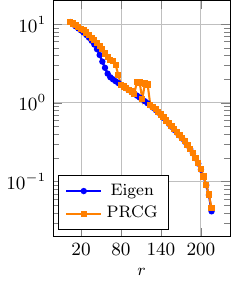}
    \end{minipage}%
    
    \caption{Distance of the subspaces $\Dist_{X, \widetilde{X}}$ as a function of the rank $r$ for the truncated eigenspace method (\texttt{Eigen}) and the \PRCG~(\texttt{PRCG}), using \emph{random initialization}. Results are shown for different system parameters, namely the system size $L$, the number of eigenvalues $p$, the disorder strength $W$, as well as different polynomial degrees $N$ and termination tolerances $\epsilon$.~\textbf{Top left:} $L = 16$, $p=16$, $W=15$, $N = 3000$ and $\epsilon = 10^{-3}$.~\textbf{Top right:} $L = 16$, $p=64$, $W=15$, $N = 1000$ and $\epsilon = 10^{-4}$.~\textbf{Bottom left:} $L = 16$, $p=16$, $W=5$, $N = 3000$ and $\epsilon = 10^{-3}$.~\textbf{Bottom right:} $L = 18$, $p=64$, $W=15$, $N = 5000$ and $\epsilon = 10^{-3}$. The plots in each row share the same y-axis scale.}\label{fig:rank_subspaces}
\end{figure}

Figure~\ref{fig:rank_subspaces} shows the subspace distance $\Dist_{X, \widetilde{X}}$ for the truncated eigenspace method and the \PRCG~(using random initialization) as a function of the rank $r$, again for $\sigma = 0$. 

The top-left panel presents the results for a system with system size $L = 16$, number of eigenvalues $p = 16$, disorder strength $W = 15$, polynomial degree $N = 3000$, and termination tolerance $\epsilon = 10^{-3}$. The top-right panel shows the results for a larger number of targeted eigenvalues, namely $L = 16$, $p = 64$, $W = 15$, $N = 1000$, and $\epsilon = 10^{-4}$. The bottom-left panel illustrates the effect of a smaller disorder strength with parameters $L = 16$, $p = 16$, $W = 5$, $N = 3000$, and $\epsilon = 10^{-3}$, while the bottom-right panel displays the results for a larger system size, namely $L = 18$, $p = 64$, $W = 15$, $N = 5000$, and $\epsilon = 10^{-3}$. 

All four plots exhibit a similar overall behavior: the subspace distance decreases with increasing rank, indicating that both methods provide increasingly accurate approximations of the true eigenspace as the rank grows. However, the truncated eigenspace method consistently achieves smaller subspace distances than the \PRCG~across all ranks. This advantage is particularly pronounced for smaller ranks, whereas for medium to large ranks both methods attain comparable subspace distances. Nonetheless, the point at which the results of both methods begin to coincide is not the same for all four parameter sets, as the advantage of the truncated eigenspace method persists to higher ranks especially for a larger number of eigenvalues $p$ or a smaller disorder strength $W$. For a larger system size $L$, on the other hand, the advantage diminishes only at larger ranks than for $L = 16$, but at a comparable fraction of the total rank range.

The shrinking advantage of the truncated eigenspace method at higher ranks is consistent with the convergence behavior observed for the mean relative eigenvalue errors --- albeit with reversed roles, since in the present setting the truncated eigenspace method yields the more accurate approximation. As before, the eventual collapse of this advantage can be linked to the ``jumps'' in the singular value spectra of the full-rank reference solutions (see Figures~\ref{fig:rank_theory} to~\ref{fig:rank_theory_L}).

These observations are in line with the underlying construction of the methods: the truncated eigenspace method directly approximates the eigenspace and, by construction, yields the optimal low-rank approximation in the \Frobenius~norm, whereas the \PRCG~minimizes a cost function primarily aimed at approximating the eigenvalues and therefore only approximates the eigenspace indirectly.

It should be further noted that it is possible to attain a better agreement of the results of the \PRCG~with those of the truncated eigenspace method by using larger polynomial degrees $N$ and smaller termination tolerances $\epsilon$. However, this not only comes at the cost of increased computational effort, but also leads to larger mean relative eigenvalue errors, indicating that the \PRCG~is no longer able to optimize the cost function in Equation~\ref{eq:pcost} as effectively and therefore fails to approximate both the eigenvalues and eigenvectors simultaneously.

\subsection{\label{subsec:convergence}Truncated Eigenspace Method versus PRCG Method}

Instead of comparing the convergence of both methods to a reference solution, we may alternatively assess the convergence of the \PRCG~towards the truncated eigenspace solution as a function of the rank, in order to evaluate its capability to approximate the truncated eigenspace method. To this end, we quantify convergence using the optimal mean relative error between the two methods, defined as
\begin{equation*}
    \epsilon_{\text{rel}}^{\text{meth}} = 
    \frac{1}{p} \sum_{i=1}^{p} 
    \frac{\left|\tilde{\lambda}_i^{\text{PRCG}} - \tilde{\lambda}_i^{\text{Eigen}}\right|}{\left|\tilde{\lambda}_i^{\text{Eigen}}\right|},
\end{equation*}
where $\tilde{\lambda}_i^{\text{PRCG}}$ and $\tilde{\lambda}_i^{\text{Eigen}}$ denote the eigenvalues computed by the \PRCG~and the eigenspace method, respectively, after applying the optimal assignment via the \Hungarian~algorithm, as described above.

\begin{figure}[htbp]
    \centering
    
    \begin{minipage}[t]{0.49\columnwidth}
        \centering
        \includegraphics{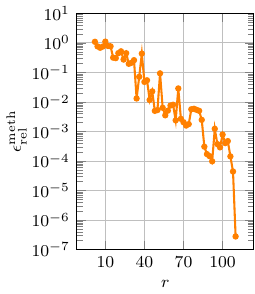}
    \end{minipage}%
    \hspace{0pt}%
    \begin{minipage}[t]{0.49\columnwidth}
        \centering
        \includegraphics{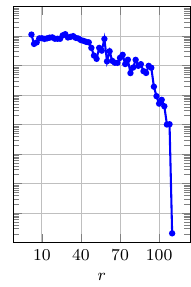}
    \end{minipage}%
    
    \vspace{-5pt}%
    
    \begin{minipage}[t]{0.49\columnwidth}
        \centering
        \includegraphics{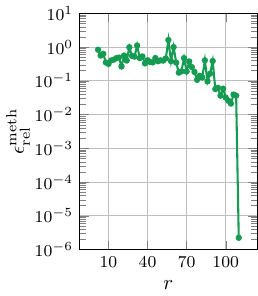}
    \end{minipage}%
    \hspace{0pt}%
    \begin{minipage}[t]{0.49\columnwidth}
        \centering
        \includegraphics{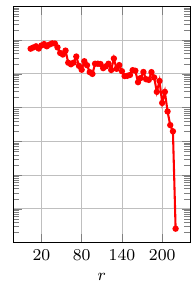}
    \end{minipage}%
    
    \caption{Mean relative eigenvalue error $\epsilon_{\text{rel}}^{\text{meth}}$ between the truncated eigenspace method and the \PRCG~using \emph{random initialization} as a function of the rank $r$. Results are shown for different system parameters, namely the system size $L$, the number of eigenvalues $p$, the disorder strength $W$, as well as different polynomial degrees $N$ and termination tolerances $\epsilon$.~\textbf{Top left:} $L = 16$, $p=16$, $W=15$, $N = 3000$ and $\epsilon = 10^{-3}$.~\textbf{Top right:} $L = 16$, $p=64$, $W=15$, $N = 1000$ and $\epsilon = 10^{-4}$.~\textbf{Bottom left:} $L = 16$, $p=16$, $W=5$, $N = 3000$ and $\epsilon = 10^{-3}$.~\textbf{Bottom right:} $L = 18$, $p=64$, $W=15$, $N = 5000$ and $\epsilon = 10^{-3}$. The plots in each row share the same y-axis scale.}\label{fig:rank_methods}
\end{figure}

In Figure~\ref{fig:rank_methods} we consider the convergence of the \PRCG~(using random initialization) towards the truncated eigenspace method by plotting the mean relative error between the two methods, $\epsilon_{\text{rel}}^{\text{meth}}$, as a function of the rank $r$ for the scenarios considered previously, for $\sigma = 0$.

For system size $L = 16$, number of targeted eigenvalues $p = 16$, disorder strength $W = 15$, polynomial degree $N = 3000$, and termination tolerance $\epsilon = 10^{-3}$ (top-left panel), the error decreases relatively smoothly with increasing rank, indicating that the \PRCG~solution converges towards the eigenspace solution as the rank $r$ is increased. Minor fluctuations can be observed, but overall the \PRCG~provides a good approximation to the eigenspace method across the rank range.

For a larger number of requested eigenvalues $p = 64$, with $L = 16$, $W = 15$, $N = 1000$, and $\epsilon = 10^{-4}$  (top-right panel), the \PRCG~still tends to converge towards the eigenspace solution, but the mean relative error remains significant and larger than for $p = 16$ for intermediate ranks. This mirrors the earlier observations that the advantage of the \PRCG~persists to higher ranks for a larger numbers of eigenvalues. 

For smaller disorder strength $W = 5$, with $L = 16$, $p = 16$, $N = 3000$, $\epsilon = 10^{-3}$ (bottom-left panel), convergence occurs predominantly for very large ranks, while intermediate and low ranks exhibit a substantial difference between the methods. This behavior reflects the slower decay of the singular values of the reshaped full-rank reference solution, consistent with the earlier discussion.

Finally, for a larger system size $L = 18$, with $p = 64$, $W = 15$, $N = 5000$, and $\epsilon = 10^{-3}$ (bottom-right panel), the \PRCG~converges towards the eigenspace solution across the entire rank range, albeit with a significant mean relative error for intermediate ranks. This is consistent with earlier observations and is comparable to the behavior in the $L = 16$ case.

Overall, these results confirm the trends observed in Section~\ref{subsec:low_rank} and show that the \PRCG~can be used to approximate the results of the truncated eigenspace method especially for a smaller number of targeted eigenvalues $p$ and larger disorder strengths $W$.

%% file: sections/conclusion.tex
\section{\label{sec:conclusion}Conclusion}

We considered the \Riemannian~low-rank matrix approach for eigenvalue problems from~\cite{Krumnow_2021}, combined with polynomial filtering, and applied this framework to systems with \gls{mbl}.

In this context, the reliability of the conventional stopping criterion of the \PRCG~is highly dependent on the system parameters and the polynomial degree. To address this issue, we proposed a new stopping criterion based on a randomized approach, along with additional implementation details centered around the operators of the intersection manifold, search direction and backtracking used in the \PRCG.

We provided extensive numerical experiments for a one-dimensional disordered spin chain with an \gls{mbl} \Hamiltonian. The results demonstrate the superiority and robustness of the proposed stopping criterion with respect to the system parameters and the polynomial degree. Moreover, the experiments show that the \PRCG~with informed initialization can improve the results of the truncated eigenspace method by up to one order of magnitude for the same rank. This advantage is particularly pronounced for small disorder strengths (small $W$) or a large number of eigenvalues (large $p$).

While these results are encouraging, the low-rank matrix approach becomes a computational bottleneck for increasing system sizes. We anticipate that extending the \Riemannian~framework from the low-rank matrix to a low-rank tensor setting is necessary to achieve competitive computational performance. Although beyond the scope of this paper, the results of our numerical experiments make us optimistic that the additional research effort for this extension will be justified by the increased accuracy of the approach.

%% file: sections/acknowledgments.tex
\begin{acknowledgments}
    We gratefully acknowledge Max Pfeffer for providing the original implementation of the \RCG~introduced in~\cite{Krumnow_2021}, on which our method builds. This work was funded by the Deutsche Forschungsgemeinschaft (DFG, German Research Foundation) under Germany's Excellence Strategy -- EXC-2047/2 -- 390685813 (Hausdorff Center for Mathematics), and through CRC 1720 -- 539309657 and CRC 1639 NuMeriQS -- 511713970.
\end{acknowledgments}

%% file: sections/data_availability.tex
\section*{Data Availability Statement}

The data are available from the authors upon reasonable request.

%% file: sections/ai_statement.tex
\section*{AI Use Disclosure}

The authors used Claude Opus 5.5 (Anthropic) for proofreading and language editing of the manuscript. The tool was instructed to identify errors in grammar, spelling, and clarity without changing the scientific content. The authors reviewed each suggested change and accepted only changes that preserved the intended meaning; they take full responsibility for the content of this article.